\documentclass[preprint,12pt]{article}

\usepackage[normalem]{ulem}
\usepackage{authblk}
\usepackage{amssymb}
\usepackage{amsmath}
\usepackage{amssymb}
\usepackage{amsmath}
\usepackage[english]{babel}
\usepackage{amsmath}
\usepackage{amsmath,amsfonts,amssymb}
\usepackage{enumitem}
\usepackage{float}
\usepackage{tabularx}
\usepackage[version=4]{mhchem}
\usepackage{ragged2e} 
\usepackage{graphicx} 
\usepackage{booktabs} 
\usepackage{tabularx} 
\usepackage{array}    
\usepackage[letterpaper,top=2cm,bottom=2cm,left=3cm,right=3cm,marginparwidth=1.75cm]{geometry}
\usepackage{multirow}
\usepackage{adjustbox}
\usepackage{makecell}
\usepackage{subcaption}
\usepackage{afterpage}
\usepackage{colortbl}
\usepackage{xcolor}
\definecolor{GGCFteal}{HTML}{007F73}

\usepackage{setspace}
\usepackage{booktabs}
\usepackage{wasysym}
\usepackage{url}
\usepackage{booktabs}
\usepackage{hhline} 
\usepackage{titlesec}
\usepackage[font=small]{caption}
\usepackage{lscape}
\usepackage{amsmath}
\usepackage{relsize}
\usepackage{lscape}
\usepackage{enumitem}
\usepackage{bm}
\usepackage{cancel}
\usepackage{verbatim}
\usepackage{ragged2e}
\usepackage{mathrsfs}
\usepackage{xcolor}
\usepackage{siunitx}
\usepackage[hidelinks]{hyperref} 
\usepackage{hyperref}

\begin{document}




\title{\textcolor{black}{Geometrical Coverage and Optical Link Feasibility for Earth--Moon Communications via a GEO Relay Constellation}}

\author[1,3]{Andrea Meneguzzo\thanks{Corresponding author: \texttt{andrea.meneguzzo.2@phd.unipd.it}}}
\author[2]{Alain J. Corso}
\author[4]{A. Garcia-Zambrana}
\author[4]{J. M. Garrido-Balsells}
\author[3,5]{Giampaolo Piotto}
\author[5,6]{Roberto Ragazzoni}
\author[1]{Marco Santagiustina}
\author[1,3]{Maria G. Pelizzo}

\affil[1]{Università di Padova, Dipartimento di Ingegneria dell'Informazione, via Gradenigo 6B, 35131 Padova, Italy}

\affil[2]{CNR-IFN, via Trasea 7, 35131 Padova, Italy}

\affil[3]{Università di Padova, Centro di Ateneo di Studi e Attività Spaziali (CISAS), via Venezia 15, 35131 Padova, Italy}

\affil[4]{WOCLab, TELMA Research Institute, Department of Communications Engineering, University of Málaga, Campus de Teatinos s/n, E-29071 Málaga, Spain}

\affil[5]{Università di Padova, Dipartimento di Fisica e Astronomia, via Marzolo 8, 35131 Padova, Italy}

\affil[6]{INAF, Osservatorio Astronomico di Padova, Vicolo dell'Osservatorio 5, 35122 Padova, Italy}

\date{}
\maketitle

\begin{abstract}
\noindent
High-capacity optical communications are an enabling technology for future lunar exploration, although atmospheric propagation and stringent pointing requirements pose challenges for Earth--Moon links. This study investigates a three-satellite geostationary Earth orbit (GEO) relay architecture, focusing on geometrical lunar coverage and the feasibility of its constituent optical links. Two GEO configurations are compared in terms of lunar visibility, pointing-angle requirements, and terminal complexity. Orbital coverage is assessed using a geometrical model validated through three-dimensional propagation with GMAT. A segment-wise link-budget and bit-error-rate analysis is then performed for the Ground--GEO feeder, inter-satellite, and GEO--Moon links, accounting for atmospheric turbulence and pointing impairments as appropriate to each segment. One configuration exhibits a daily geometrical blackout of approximately 110 minutes, whereas the alternative eliminates this geometrical interruption at the cost of increased terminal complexity. Under the stated clear-sky and system-design assumptions, the link analysis yields positive margins, supporting the potential of GEO relays for high-capacity lunar optical communications.

\end{abstract}


\section{Introduction}
\label{sec1}
\justify
Over the past few decades, laser technology has attracted increasing attention due to its versatility across a wide range of space applications, including orbital debris removal \cite{khomich2025laser}, attitude control \cite{hayashibara2024improved}, power transmission \cite{zheng2024wireless}, and telecommunications \cite{kaushal2017free}, as well as more futuristic concepts such as laser-based propulsion for deep space and solar system exploration \cite{lubin2022path, yu2018brief, santi2023swarm}. 
\\
Among these various emerging technologies, those enabling efficient power delivery to a target, as well as those that ensure continuous and reliable communications between Earth and satellites, are among the most promising for near-term applications.
For instance, the ability to remotely supply power to systems such as rovers, landers, and solar panels is made possible by directing an infrared high-power laser beam toward a designated target. This approach, known as Optical Power Beaming (OPB) \cite{naqbi2025optical} or Laser Wireless Power Transfer (LWPT) \cite{li2022survey}, allows targeted energy delivery that can be converted into electrical power using high-efficiency photovoltaic receivers \cite{cichelli2025photovoltaic, lozano2025gallium}.
Achieving high conversion efficiency enables systems operating in harsh or critical conditions to be powered more effectively, thus extending their operational lifetime by reducing the frequency of battery charging and discharging \cite{zheng2024wireless}. 
\\
Wireless optical communication, also known as Free Space Optics (FSO) communication, is another application of laser technology in space. FSO presents several advantages with respect to traditional radio frequency (RF), including higher bandwidth and data rates, more compact and lightweight antennas, and reduced power consumption. Although FSO communication also exhibits some challenges related to laser propagation through the Earth atmosphere, such as attenuation due to turbulence, scattering, absorption, and weather conditions \cite{al2020survey, guo2025experimental}, it remains a promising solution for efficient space communications in upcoming human missions, such as within the framework of NASA’s Artemis program \cite{smith2020artemis}. The absence of lunar atmosphere makes FSO communication well-suited for communication between the lunar surface and Earth's upper space, as demonstrated by NASA’s Lunar Laser Communication Demonstration (LLCD) experiment aboard the LADEE mission in 2013 \cite{boroson2014lunar}. 
\\
However, the presence of the Earth's atmosphere introduces a degradation of any direct-to-Earth surface optical link, with fading effects being particularly pronounced in the uplink. 
An interesting approach to overcome this issue is by introducing a relay station. Although the optical link between the ground and the relay satellite still passes through the atmosphere, the use of an Earth-orbiting station allows for better control of the laser beam divergence and transmitted power, making atmospheric effects easier to manage and avoiding them on the optical link between the orbiting station and the Moon. However, a single intermediate relay station cannot guarantee a continuous 24-hour coverage link, so that a constellation of satellites is required. For optical links, orbital architecture is not only a coverage problem. Since narrow optical beams impose stringent pointing, acquisition, and tracking requirements, the stability of the Earth-facing geometry becomes a key design driver. In this sense, GEO relays are particularly attractive because they reduce ground-segment handovers and allow the atmospheric optical feeder link to be operated under quasi-static pointing conditions. \\
\textcolor{black}{
In this work, a three-satellite GEO constellation is investigated as a candidate architecture for bidirectional Earth--Moon optical communications through a single Earth ground station (GS).
The central contribution is a comparison of two relay configurations that differ in their achievable geometrical lunar coverage, pointing-angle requirements, and terminal complexity. The orbital analysis is complemented by a segment-wise assessment of the Ground--GEO, GEO--GEO, and GEO--Moon optical links, including pointing impairments and atmospheric turbulence, where applicable. 
From a telecommunications perspective, particular attention is devoted to transmitter-aperture optimization, keeping the transmitted optical power fixed and treating the aperture as the primary design driver. The resulting effects on beam divergence and segment-dependent losses are investigated. Beyond the conventional link-budget assessment, link performance is evaluated also in terms of BER, adopting a generalized uplink formulation that jointly accounts for atmospheric turbulence, non-zero boresight displacement, and pointing jitter. A reference Data Rate of 1 Gbit/s is adopted as baseline for the performance assessment of all propagation segments. However, the analysis is also extended to significantly higher Data Rates to investigate the maximum performance achievable of the proposed architecture. This extended analysis provides insight into the potential for future capacity improvements. At the reference Data Rate, the architecture could support high-volume scientific data return and other future lunar communication services.
}

\section{Satellite configuration}
\label{sec2}
\justify

{\color{black}
The orbital design aims to maintain geometrical visibility of the ground station and the lunar terminal. A two-dimensional geometrical analysis is first performed and subsequently checked against three-dimensional orbital propagation using GMAT.
}

\subsection{Continuous coverage of the terrestrial ground station}
\label{subsec1}
\begin{figure}[H] 
    \centering
\includegraphics[width = 0.45\textwidth]{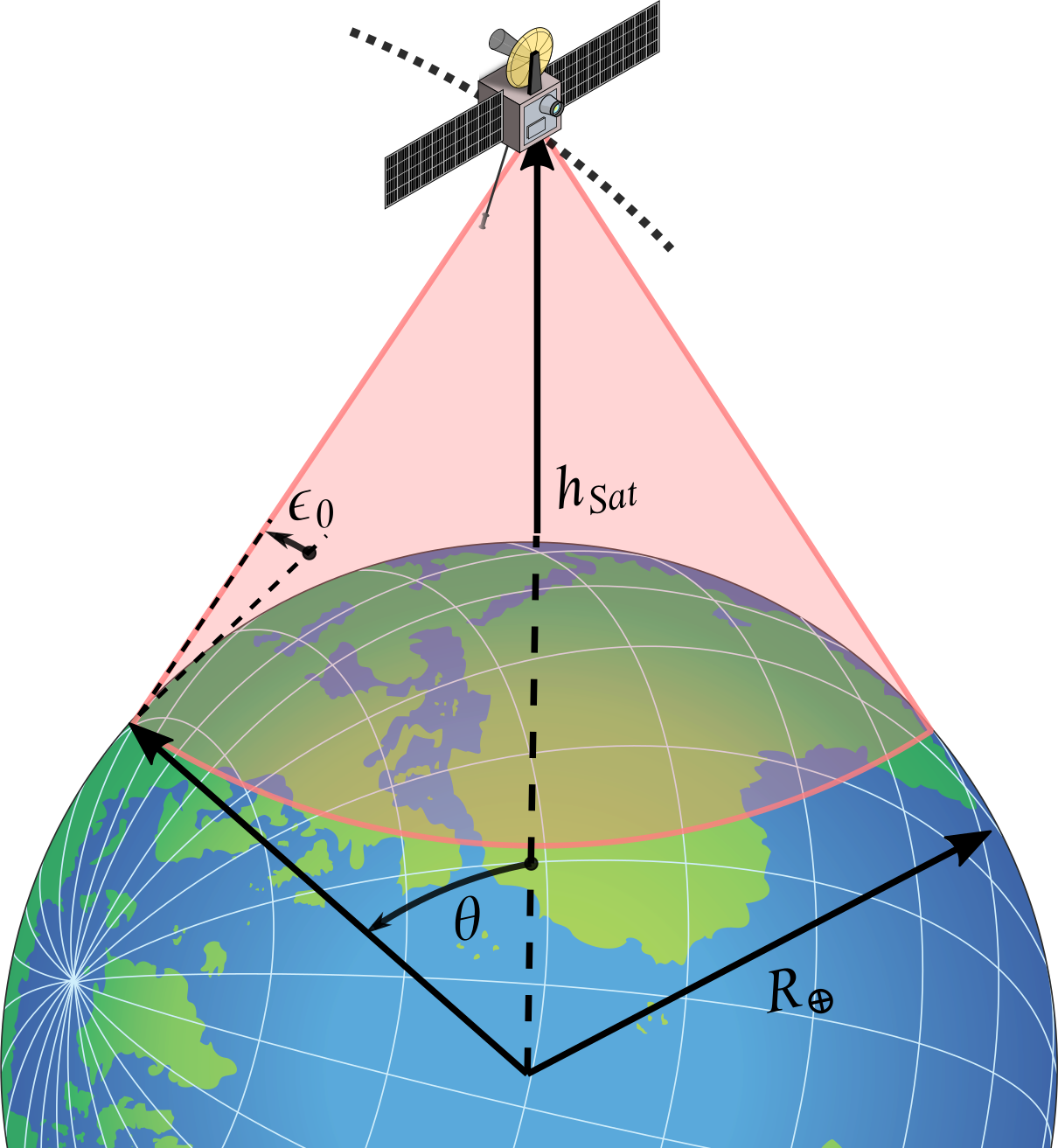}
    \caption{Definition of the geocentric half-angle $\theta$ subtended by the satellite footprint.}
\label{fig:footprint}
\end{figure}

\justify
The first requirement can be achieved by deploying satellites in equatorial $(i=0^\circ)$ or polar $(i=90^\circ)$ orbit. A satellite in a circular orbit at altitude $h_{Sat}$ defines a conical field of view through its line of sight (see Figure \ref{fig:footprint}). This cone intersects the Earth’s surface, defining the satellite footprint, which subtended the geocentric half-angle $\theta$ \cite{ali2002predicting}  
\begin{equation}
\theta = \arccos{\left( \frac{R_{\oplus}}{R_{\oplus} + h_{Sat} }\cos{\epsilon_{0}} \right)} - \epsilon_{0}
\label{eq:Central_Angle}
\end{equation}
where $R_{\oplus}$ is the Earth’s radius, and $\epsilon_{0}$ is the minimum elevation angle with respect to the GS at which the optical communication link can be established. According to \cite{refaai2023cooperative}, $\epsilon_{0}= 10^{\circ}$, a value for which atmospheric attenuation is considered still acceptable. 

\justify
For a GS located at a generic latitude \emph{$\phi$}, the satellite's maximum longitudinal arc of visibility $2\theta_{\phi}$ can be derived from spherical trigonometry as \cite{zhu2022laser}
\begin{equation}
\theta_\phi = \arccos \left( {\frac{\cos{\theta}-\sin{\phi_{Sat}}\sin{\phi}}{\cos{\phi}\cos{\phi_{Sat}}}} \right)
\label{eq:ThetaL_Opt}
\end{equation}
where $\phi_{Sat}$ is the satellite's latitude. For equatorial orbit Equation \ref{eq:ThetaL_Opt} simplifies as
\begin{equation}
\theta_{\phi,eq} = \arccos \left( {\frac{\cos{\theta}}{\cos{\phi}}} \right)
\label{eq:ThetaL_Opt_eq}
\end{equation}
and visibility is possible only when $\lvert (\phi - \phi_{\text{Sat}})\rvert \leq \theta$ and $\lvert (\Lambda - \Lambda_{\text{Sat}}) \rvert \leq \theta$, where $\phi$ and $\phi_{Sat}$ are the latitude of the GS and of the satellite, while $\Lambda$ and $\Lambda_{Sat}$ are the longitude of the station and satellite. \\
In the case of equatorial orbit ($i$ = 0 $^\circ$), the minimum number ($N_{\mathrm{Sat}}$) required to ensure continuous 24-hour coverage of a single GS is
\begin{equation}
N_{\mathrm{Sat}} = \frac{\pi}{\theta_{\phi,eq}}\left (1- \frac{T_S}{T_{\oplus}} \right)
\label{eq:Nsat}
\end{equation}
\justify
where \emph{\(T_{S}\)} is the satellite's orbital period, while \emph{\(T_{\oplus}\)} is the Earth's orbital period. $N_\mathrm{Sat}$ depends on the orbital altitude $h_{Sat}$ of the constellation and on the GS latitude $\phi$, as shown in Table \ref{tab:N_E}. \\
Non-equatorial orbits introduce diurnal longitudinal variation, causing parts of the arc to be out of view of the ground station for part of the day. Additional orbital planes with different RAANs are therefore required, increasing the number of satellites needed for continuous 24-hour GS coverage \cite{huang2021multi, jeon2024communication}.
An important exception is the case of polar orbits serving high-latitude GSs. Since all polar orbital
planes intersect the vicinity of the poles, continuous coverage can be achieved
through a suitable distribution of satellites within a single orbital plane. This is
generally not the case for GSs located at lower latitudes, for which
multiple orbital planes with different RAAN values may be required to guarantee
uninterrupted coverage.
Following the Walker-Beste optimization strategy, the minimum number of
satellites required for continuously covering a GS at latitude $\phi$ using polar orbits,
can be preliminarily estimated from simple geometric considerations as \cite{adams1987circular, wertz1999space, beste2007design}.
\begin{equation}
N_{Pol} = 
\begin{cases} 
    \left\lceil \dfrac{\pi^2}{\theta \cdot \arcsin\left(\dfrac{\sin\theta}{\cos\phi}\right)} \right\rceil, & \text{if } \phi \leq 90^\circ - \theta \\[2ex]
    \left\lceil \dfrac{\pi}{\theta} \right\rceil, & \text{if } \phi > 90^\circ - \theta
\end{cases}
\end{equation}
\justify
where the longitudinal arc of visibility is given by $\theta$. \\
Table \ref{tab:N_E} reports the total  number of satellites required to ensure continuous coverage of the GS placed at different latitudes. 
For equatorial orbit, the increase of $N_\mathrm{Sat}$ with GS latitude is due to the lower elevation angles achieved by the satellites above the local horizon, which shorten the time each satellite remains within the line of sight of the GS. As the orbital altitude increases, the required number of satellites decreases significantly, ranging up to 3 for MEO orbits and down to a single satellite for GEO. Nevertheless, the main drawback in the equatorial orbits is the inherent geographical limitation, as it precludes coverage with GSs located at high latitudes. For instance, although in equatorial GEO only one satellite is required, coverage at latitudes higher than 71$^\circ$ is precluded.
To provide continuous coverage to GSs located beyond the latitude range accessible to an equatorial
GEO satellite, polar orbits represent the most suitable alternative. As shown
in Table \ref{tab:N_E}, continuous coverage can already be achieved with a single orbital
plane, requiring six satellites for a polar orbit at 2,000 km altitude, four satellites with a polar orbit at 8000 km, and three satellites at 22,000 km altitude.
Therefore, although polar configurations remove the geographical limitations of
equatorial systems and enable coverage at arbitrarily high latitudes, the number
of satellites required is always higher than the equatorial counterpart.

\begin{table}[H]
\centering
\begin{tabular}{|l|l|c|c|c|c|c|}
\hline
\textbf{Type} & \textbf{Orbit} & \textbf{h$_{Sat}$ (km)}
& \multicolumn{1}{c|}{$\phi = 0^\circ$}
& \multicolumn{1}{c|}{$\phi = 20^\circ$}
& \multicolumn{1}{c|}{$\phi = 40^\circ$}
& \multicolumn{1}{c|}{$\phi = 60^\circ$} \\
\cline{4-7}
& & 
& $N_{Sat}$
& $N_{Sat}$
& $N_{Sat}$
& $N_{Sat}$ \\
\hline

\multirow{5}{*}{Equatorial}
& LEO & 300   & 18 & ND & ND & ND \\
& LEO & 2000  & 6  & 7  & ND & ND \\
& MEO & 8000  & 3  & 3  & 4  & ND \\
& MEO & 22000 & 2  & 2  & 2  & 3 \\
& GEO & 36000 & 1  & 1  & 1  & 1 \\
\hline

\multirow{5}{*}{Polar}
& LEO & 300   & 334 & 314 & 256 & 167 \\
& LEO & 2000  & 33  & 31  & 26  & 6$^*$ \\
& MEO & 8000  & 12  & 11  & 4$^*$  & 4$^*$ \\
& MEO & 22000 & 8  & 7  & 3$^*$  & 3$^*$ \\
& GEO & 36000 & 7  & 3$^*$  & 3$^*$  & 3$^*$ \\
\hline

\end{tabular}
\caption{Minimum number of satellites for equatorial and polar constellations at different altitudes and GS latitudes. The $^*$ indicates that the GS coverage is achieved with one orbital plane.}
\label{tab:N_E}
\end{table}

\justify
From an operational perspective, an equatorial orbit also simplifies the tracking architecture. In particular, the ground track of the satellite is almost a straight line along the Equator, and it repeats along the various orbits, keeping azimuth and elevation angles nearly constant.
In contrast, non-equatorial orbits introduce significant complexities to the tracking architecture due to the diurnal declination variation of the longitudinal arc, resulting in a higher number of beam handovers.
Furthermore, for both orbital configurations, at the end of each transit, a short period is needed for the station to lock the next satellite, usually involving an azimuth and elevation sweep of several degrees, which causes a temporary interruption of the link. 
Higher orbits reduce the number of such disconnections, down to the case of equatorial GEO, where there are no disconnections. An alternative strategy to avoid disconnections in non-GEO orbits, but at a higher cost, is the duplication of the ground-based transmitter/receiver telescope. In this configuration, one telescope continuously tracks the current satellite, while the second is pre-aligned to acquire the subsequent one. If the constellation is designed to provide partial overlapping visibility between consecutive satellites, repositioning interruptions can be effectively avoided. \\
Finally, from a cost perspective, the use of equatorial GEO remains the most advantageous. Although low-Earth orbit architectures benefit from lower launch and production costs, they require complex tracking systems and a greater number of satellites. Moreover, the larger number of terminals requires more in-orbit beam handovers to direct the beam toward the Moon. This further complicates the in-orbit tracking system and requires higher pointing accuracy. In contrast, in equatorial GEO, a single dedicated tracking terminal is sufficient, as the satellite is almost always stationary at the same point \cite{li2025overview}.
The advantage of equatorial GEO orbit is also consolidated by its long lifetime. Satellites in low Earth orbits have a much shorter operational lifetime (5 years). This necessitates costly design and launch cycles to ensure service continuity. In GEO instead, satellites have a longer lifetime, typically of the order of 15 years \cite{charrat2025optical}. The MEO orbit, on the other hand, represents a compromise. Nevertheless, the need to deploy multiple nodes and the requirement for dynamic tracking procedures confirm the equatorial GEO configuration as the ideal and most sustainable option for this specific application. 
In conclusion, considering low-to-mid GS latitudes (i.e. $\phi < 71^\circ$), equatorial GEO appears to be the best candidate to ensure continuous coverage. Hereafter, only equatorial GEO constellations will be considered.

\subsection{Continuous coverage of the lunar surface}
\label{subsec2}
\begin{figure}[H] 
    \centering
\includegraphics[width = 0.5\textwidth]{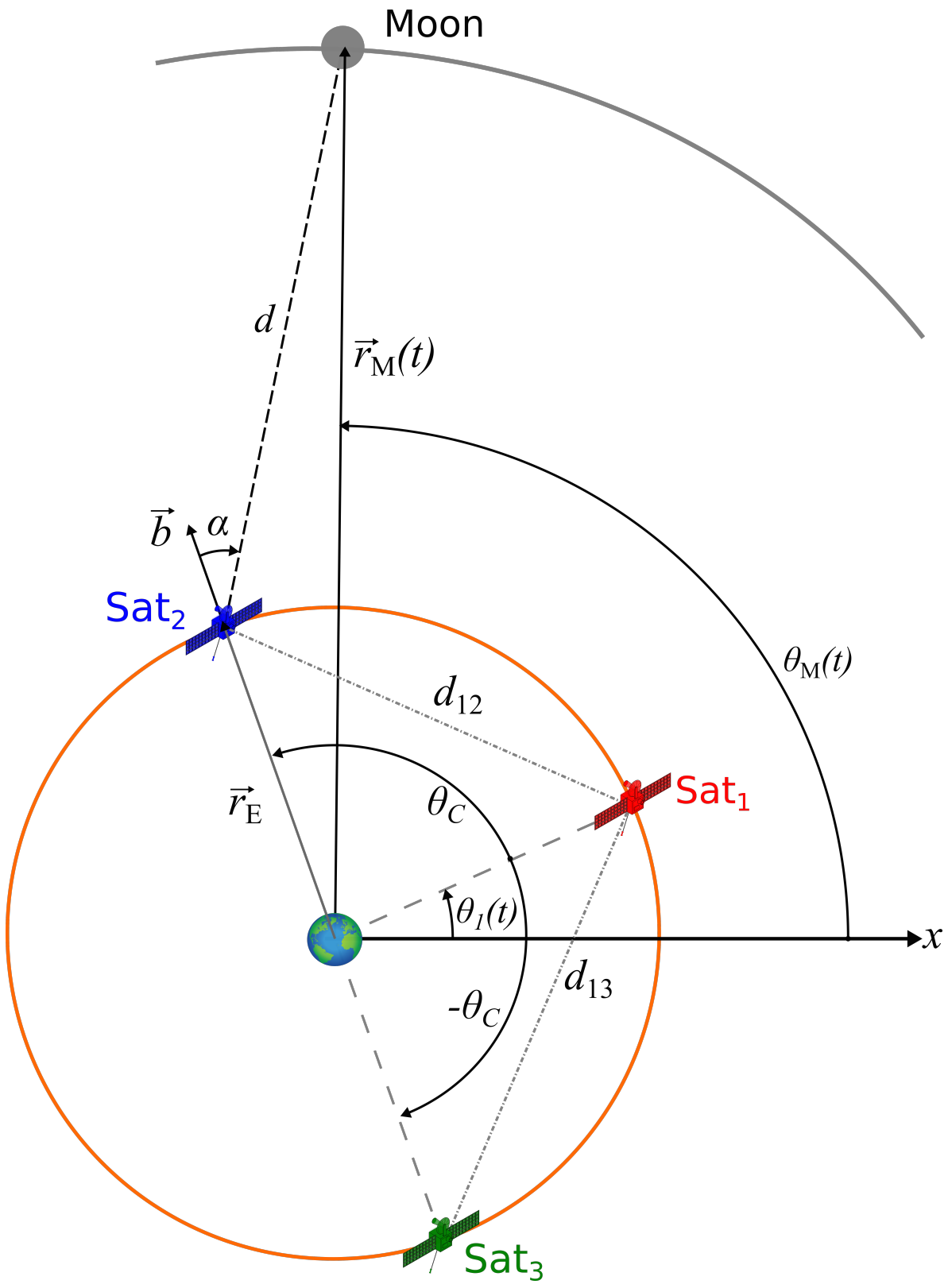}
    \caption{2D orbital model.}
\label{fig:linkorbit}
\end{figure}

\justify
{\color{black}For an equatorial GEO constellation, the analysis investigates whether three satellites can provide uninterrupted geometrical visibility of the lunar terminal in both communication directions. The first satellite (Sat${_1}$), hereafter referred to as the master satellite, is positioned above the GS to maintain a continuous line of sight to the ground terminal.} The other two satellites (Sat${_2}$ and Sat${_3}$), hereafter referred to as relay satellites, are placed in longitudinally shifted slots at angles of $\pm \theta_C$ relative to Sat${_1}$. Figure \ref{fig:linkorbit} shows the preliminary 2D orbital model adopted for the design of the GEO constellation. The geometry shows that a satellite can point to the Moon only if its pointing angle 
$\alpha$, defined as the angle between the vector opposite to the satellite nadir direction and the satellite–Moon vector, lies within the range [-90$^\circ$, 90$^\circ$] (see Figure \ref{fig:linkorbit}). Such a range of values has been selected by envisioning the transmitter/receiver telescope of the relay satellites mounted on a gimbal system. 

\begin{figure}[H] 
    \centering
\includegraphics[width = 0.9\textwidth]{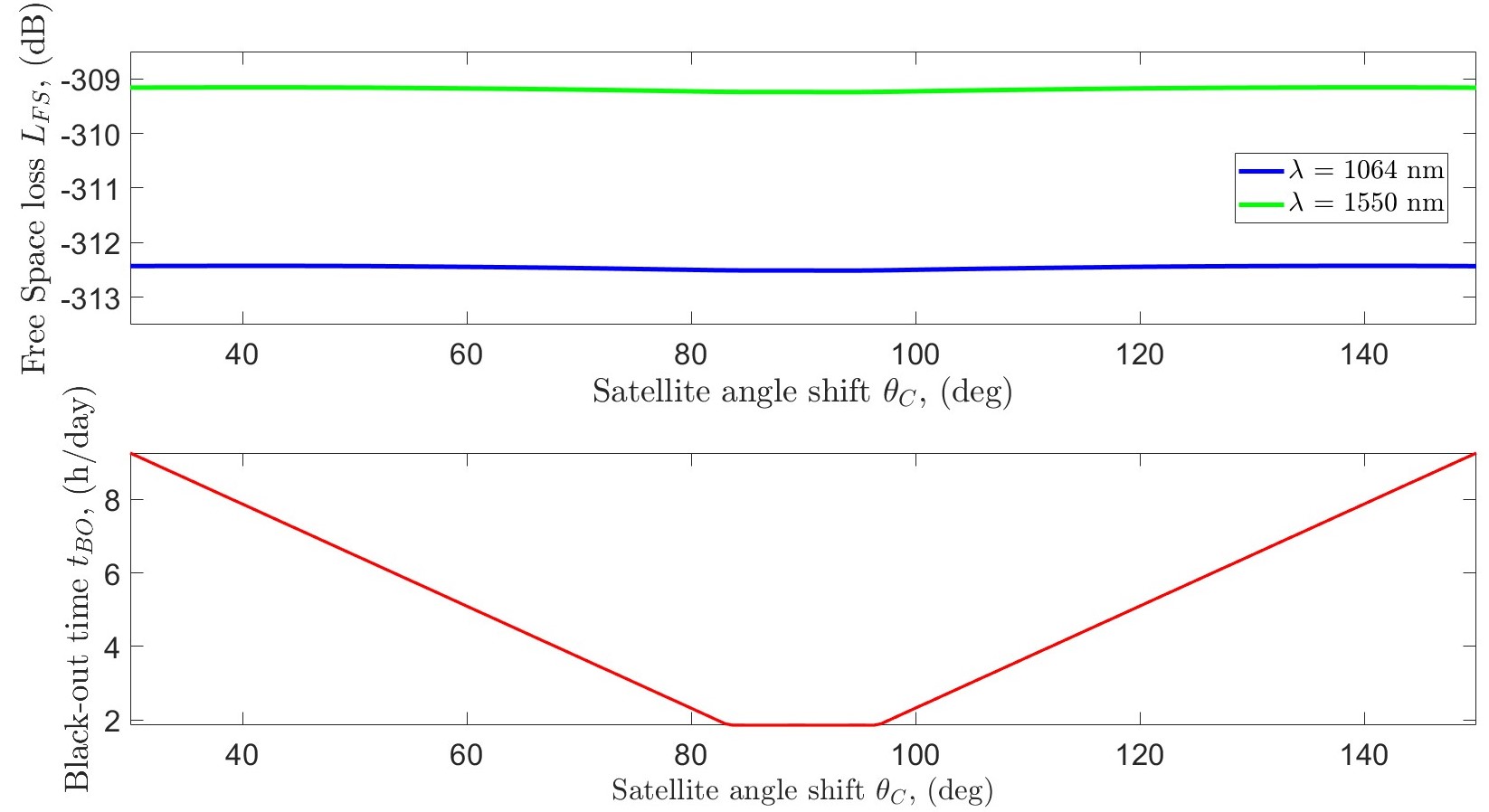}
    \caption{Configuration A. Satellites-Moon average free space attenuation $L_{\mathrm{FS}}$ (top panel) and black-out time $t_{\mathrm{BO}}$ computed as a function of the longitudinal satellites shift angle $\theta_{C}$ (bottom panel).}
\label{fig:Theta_C_optimization}
\end{figure}

\noindent
The distance between a satellite (e.g. Sat$_{2}$ in Figure \ref{fig:linkorbit}) and the Moon is given by
\begin{equation}
    d(t) = \left| \vec{r}_{\mathrm{M}}-\vec{r}_{\mathrm{E}}\right|=\sqrt{r_{\mathrm{E}}^{2} + r_{\mathrm{M}}(t)^{2} - 2r_{\mathrm{E}}r_{\mathrm{M}}(t)\cos({\theta_{\mathrm{E}}(t) - \theta_{\mathrm{M}}(t)})}
    \label{eq:Sat_Moon_dist}
\end{equation}
where $r_{\mathrm{E}}=r_{\oplus}+h_{\mathrm{GEO}}$, $r_{\mathrm{M}}(t)$ is the instantaneous geocentric Moon distance, $\theta_{\mathrm{M}}(t)$ is the Moon orbital angle, $\theta_{\mathrm{E}}(t)$ is the instantaneous satellite orbital. In this analysis, the instantaneous geocentric Moon distance $r_{\mathrm{M}}(t)$ and the Moon orbital angle $\theta_{\mathrm{M}}(t)$ are computed using the Keplerian equations, which could be find in \cite{curtis2019orbital}. $\theta_{\mathrm{E}}(t)$ is instead retrieved from the circular angular kinematic equation. 
The pointing angle $\alpha$ of the relay satellite can be computed as
\begin{equation}
\alpha = \arctan\left(
\frac{ 
    \| (\vec{r}_{\mathrm{M}}-\vec{r}_{\mathrm{E}}) \times \vec{r}_{\mathrm{E}} \| 
}{ 
    (\vec{r}_{\mathrm{M}}-\vec{r}_{\mathrm{E}}) \cdot \vec{r}_{\mathrm{E}} 
} \right)
\label{eq:Pointing}
\end{equation}
whereas the GEO satellites - Moon free-space attenuation $L_{\mathrm{FS}}(t)$ as \cite{ciaramella2023designing}
\begin{equation}
L_{\mathrm{FS}}(t) = \left(\frac{\lambda}{4 \pi d(t)}\right)^2 
\label{eq:Losses_Freespace}
\end{equation}
where $\lambda$ denotes the operating wavelength of the optical link. In this work, two optical bands centered at 1064 nm and 1550 nm are investigated to conduct a comparative performance analysis. This selection is strategically driven by a lower atmospheric attenuation and from a technological maturity point of view.
\\
Two different configurations were studied. In the first one, referred to as Configuration A, only Sat${_2}$ and Sat${_3}$ establish a link with the Moon, while Sat${_1}$ is dedicated exclusively to communicating with the GS and relaying signals to the relay satellites. Although the Moon may occasionally be visible from Sat${_1}$, it is deliberately not used for direct transmission. This approach reduces the overall constellation complexity, as only the relay satellites need to track the Moon with a transmitting/receiving system, while they themselves can be easily tracked by the master satellite. The choice between Sat${_2}$ and Sat${_3}$ for lunar transmission is based on their instantaneous distance to the lunar surface, with the closest satellite being selected. 
\\
The second configuration, hereafter referred to as Configuration B, foresees all satellites establishing a link with the Moon. In this case, each satellite must be equipped with an Earth-Moon transmitting/receiving system capable of tracking the Moon. The actual satellite used for the link is again selected based on distance to the lunar surface.
\\
Simulations using the 2D model were performed for both configurations over a 180-day time window, evaluating the average, maximum, and minimum free-space attenuation as well as the average blackout time $t_{\mathrm{BO}}$ as a function of the constellation longitudinal angle $\theta_C$. {\color{black}Here, the geometrical blackout time $t_{\mathrm{BO}}$ is defined as the period during which no satellite can establish a line of sight to the Moon within its assumed pointing-angle range.} 
For Configuration A, simulations show that the average  $L_{\mathrm{FS}}$ is not significantly dependent on the constellation angle $\theta_C$, as it varies only slightly with this angle. The minimum average attenuation occurs at $\theta_C = 90^\circ$, with a value of $-312.5$ dB at $\lambda=1064$ nm and $-309.2$ dB at $\lambda=1550$ nm (see Figure \ref{fig:Theta_C_optimization}-top panel). Unfortunately, this configuration is affected by link blackouts. As reported in Figure \ref{fig:Theta_C_optimization}-bottom panel, the lowest average blackout time $t_{\mathrm{BO}}$ occurs for $\theta_C$ between $83^\circ$ and $97^\circ$, at approximately 110 minutes per day. Simulations demonstrate that $t_{\mathrm{BO}}$ can be eliminated by using a configuration with $\theta_C = 90^\circ$ and extending the pointing angle range to $[-100^\circ, 100^\circ]$. 

\begin{figure}[H] 
    \centering
    \includegraphics[width = 0.9\textwidth]{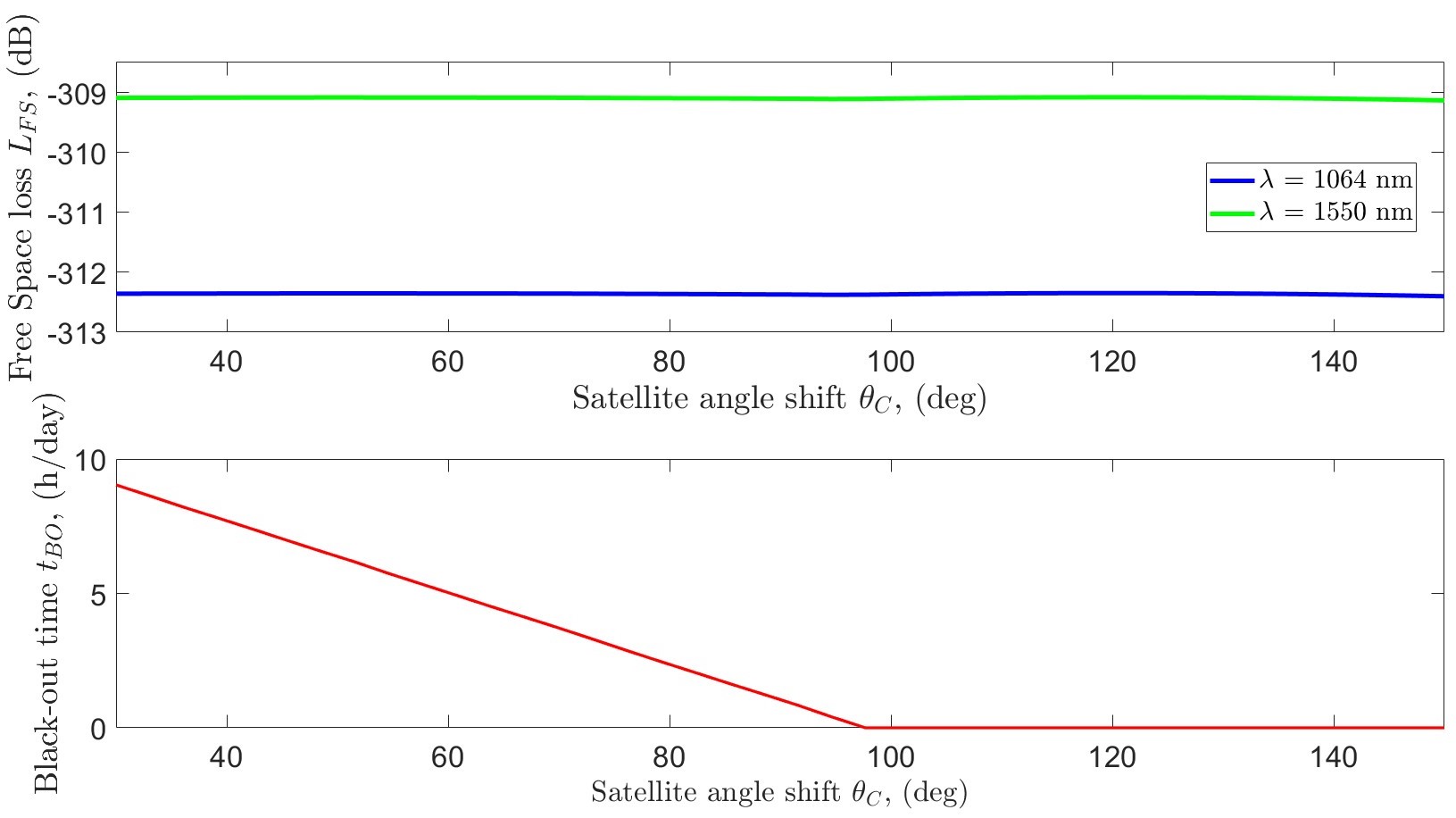}
    \caption{ Configuration B. Satellites-Moon average free space attenuation $L_{\mathrm{FS}}$ (top panel) and black-out time $t_{\mathrm{BO}}$ computed as a function of the longitudinal satellites shift angle $\theta_{C}$ (bottom panel).}
    \label{Link2}
\end{figure}

\noindent
{\color{black}Configuration~B eliminates the geometrical blackout, providing uninterrupted lunar coverage for $\theta_C > 98^\circ$. The corresponding average free-space attenuation differs by approximately $0.2$ dB for both wavelengths (see Figure~\ref{Link2}).} Moreover, it can be observed that for a constellation with $\theta_C = 120^\circ$, the required pointing angle $\alpha$ working range is minimized, lying between $-68^\circ$ and $68^\circ$. 

\justify

\begin{figure} [H]
    \centering
    \includegraphics[width = 1\textwidth]{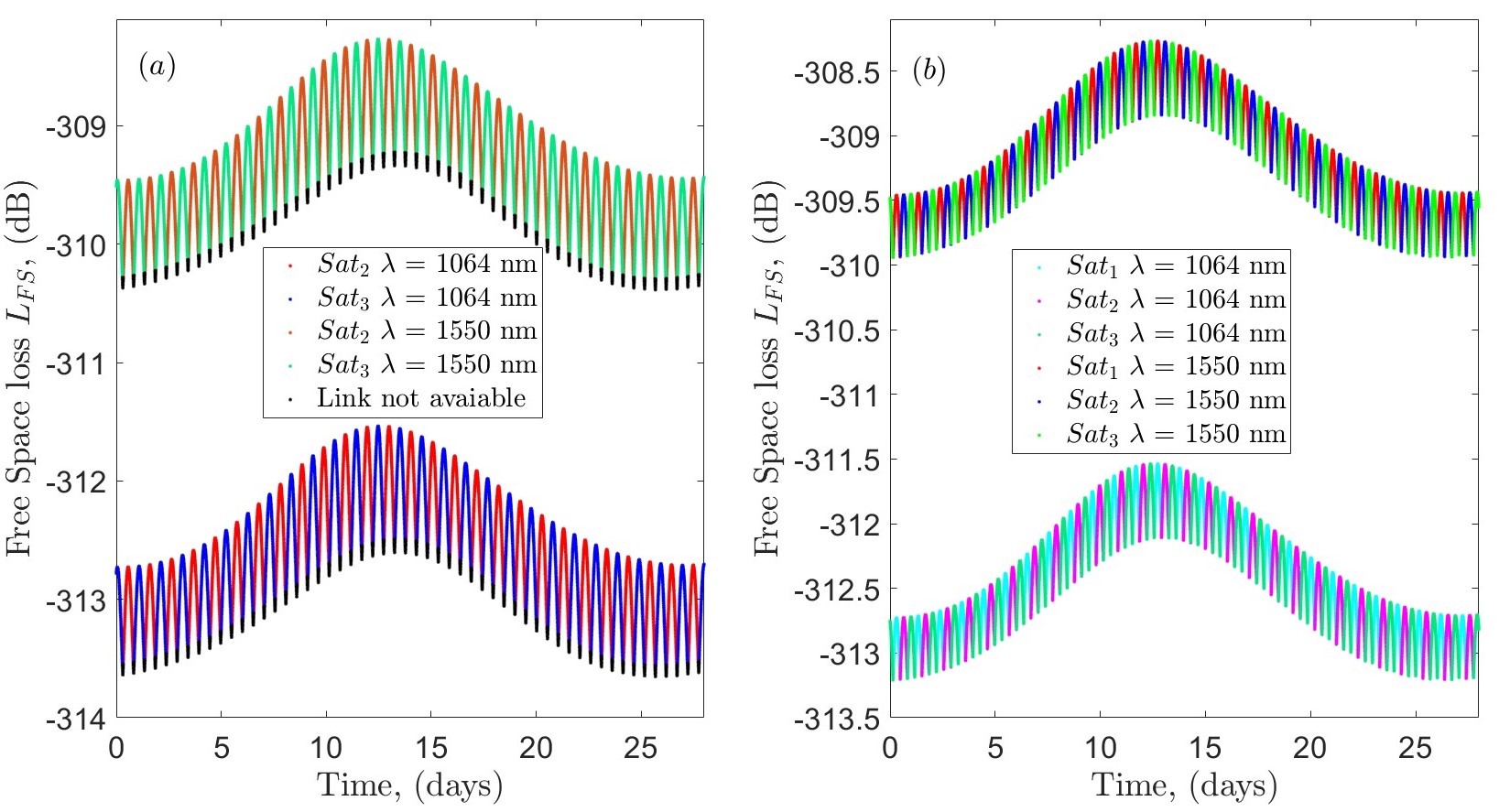}
    \caption{3D simulation. Free space attenuation over a lunar orbital period. (a) refers to Configuration A, while (b)  refers to Configuration B.}
    \label{fig:LFS_3D_Model}
\end{figure}

The results obtained from the 2D analytical model were subsequently validated through a 3D orbital propagation performed with the General Mission Analysis Tool (GMAT) \cite{hughes2014}, setting 12 May 2025 as the initial epoch, while the Moon’s position was derived from ephemerides. Such simulations were performed for the optimum constellation configurations determined with the 2D model: Configuration A with $\theta_C=90^\circ$ and Configuration B with $\theta_C=120^\circ$. Figure \ref{fig:LFS_3D_Model} reports the value of $L_{FS}$ along the simulation window, indicating which satellite is in operation and if there is a blackout. Such analysis confirms the outcomes of the 2D model, exhibiting only minor discrepancies, as shown in Table \ref{tab:3Dresume}.

\begin{table}[H]
 \centering
 \begin{tabular}{ |c|c|c|  }  
 \cline{2-3}
  \hline
 \bfseries Terms & \bfseries Configuration A & \bfseries Configuration B   \\
  \hline
 Black-out time (minutes/day) &  108  &  0 \\
 Average \(L_{FS}\) (dB) @1064 nm &  -312.6  & -309.3 \\
 Average \(L_{FS}\) (dB) @1550 nm &  -312.4  &  -309.1 \\
 Pointing angle $\alpha$  working range (deg) &  $-90^\circ, +90^\circ$  &  $-68^\circ, +68^\circ$ \\
 Out of plane angle $\beta$  working range (deg) &  $-31.8^\circ, +32.0^\circ$  &  $-31.7^\circ, +32.0^\circ$ \\
 
 \hline
 \end{tabular}
 \caption{Results of the 3D simulation for configurations A and B.}
 \label{tab:3Dresume}
\end{table}

\section{Segment-Wise Optical Link Analysis}
\label{sec3}
\justify
{\color{black}The Earth--Moon optical route is analysed segment by segment to account for the different propagation conditions encountered along the relay path.} The first segment corresponds to the Ground--GEO optical feeder link, established between the GS and the master satellite through the Earth's atmosphere. This is the most critical segment from a free-space optical communication perspective, as it is affected by atmospheric attenuation, scintillation, beam spreading, beam wander, and pointing errors. The second segment transfers the signal between the master satellite and a relay satellite. The final segment connects a GEO satellite to the lunar surface station. Unlike the Ground--GEO feeder, the GEO inter-satellite and GEO--Moon links propagate essentially in vacuum, so their performance is mainly determined by free-space loss, telescope gains and pointing accuracy. This segmentation is consistent with the rationale of using GEO relays: the most demanding optical feeder is operated under a quasi-static Earth-facing geometry, while the long-distance lunar links avoid atmospheric turbulence.
The GS will be equipped with a telescope mounted on a tracking system that enables fine pointing of the GEO master satellite. The telescope will have a primary mirror with an aperture $W_{T_{0}}$. It will also include fast steering mirrors and adaptive optics with real-time feedback control systems to maintain the alignment between the transmitter and the GEO satellite receiver within a few microradians and to mitigate atmospheric effects. The telescope is designed for use in both uplink and downlink operations.  In the downlink, the full telescope pupil is used to collect the signal, whereas in the uplink only a portion of the telescope pupil will be employed, as will be described later. Thus, the receiving diameter of the telescope is $D_{R_{0}}$, while in transmission the telescope is characterized by an equivalent diameter $W_{T_{0}}<D_{R_{0}}$. A dedicated in-fiber circuit will implement the optical functions required for signal modulation and demodulation.
The optical terminal description is intended to define the assumptions required for the link-budget calculation, rather than to provide a detailed opto-mechanical design.
After the telescope, \textcolor{black}{and according with \cite{shawe2025advances, zhang2020design}}, a fast steering mirror (FSM) is used for fine control of the pointing, making it reasonable to assume that the system can reach a pointing error on the order of 1-3 $\mu$rad. Since the system will work in two optical bands, a dichroic beam splitter (DBS) is used to separate the optical path of the beam coming from the transmitting system and the received signal, {\color{black}which is collected by a photodetector (PD) and subsequently demodulated in the electrical receiver.}
The transmitting system is composed of a laser source, an in-fiber optical system that operates the modulation of the beam, a low-noise optical amplifier $A$, and a collimating system. The laser beams adopted in the link are assumed to have a Gaussian profile. After the DBS, the received signal is instead collimated and filtered by a Band-pass filter (BPF) to improve the system's Signal-to-Noise ratio (SNR). 
\textcolor{black}{A beam splitter (BS) is used to collect a small part of the beam (i.e. 5\%) for the focal plane array (FPA). A band-pass filter (BPF), placed downstream of the BS, suppresses out-of-band background radiation originating from external sources, while allowing the optical signal to pass through. The focal plane array (FPA) accurately determines the position of the incoming beam within the telescope's field of view and provides the feedback signal required to control the fast-steering mirror (FSM), thereby compensating for residual pointing errors arising from satellite attitude fluctuations. This subsystem is hereafter referred to as the Acquisition, Tracking, and Pointing (ATP) system.}
{\color{black}The remaining optical signal is coupled into the receiving fiber and directed to the photodetector; the resulting electrical signal is then processed for data recovery.}\\
The lunar station is assumed to be on the visible side of the Moon and equipped with a telescope having an aperture in the one-meter class \cite{maillard2021moon}, mounted on a platform and equipped with an FSM that allows fine tracking correction. \\
Finally, for the link-margin evaluation, a Data Rate ($R$) of 1 Gbps and a Receiver Sensitivity ($N_b$) of 255 photons/bit \cite{giggenbach2023link} were assumed.

 \begin{figure}[H] 
     \centering
     \includegraphics[width = 0.9\textwidth]{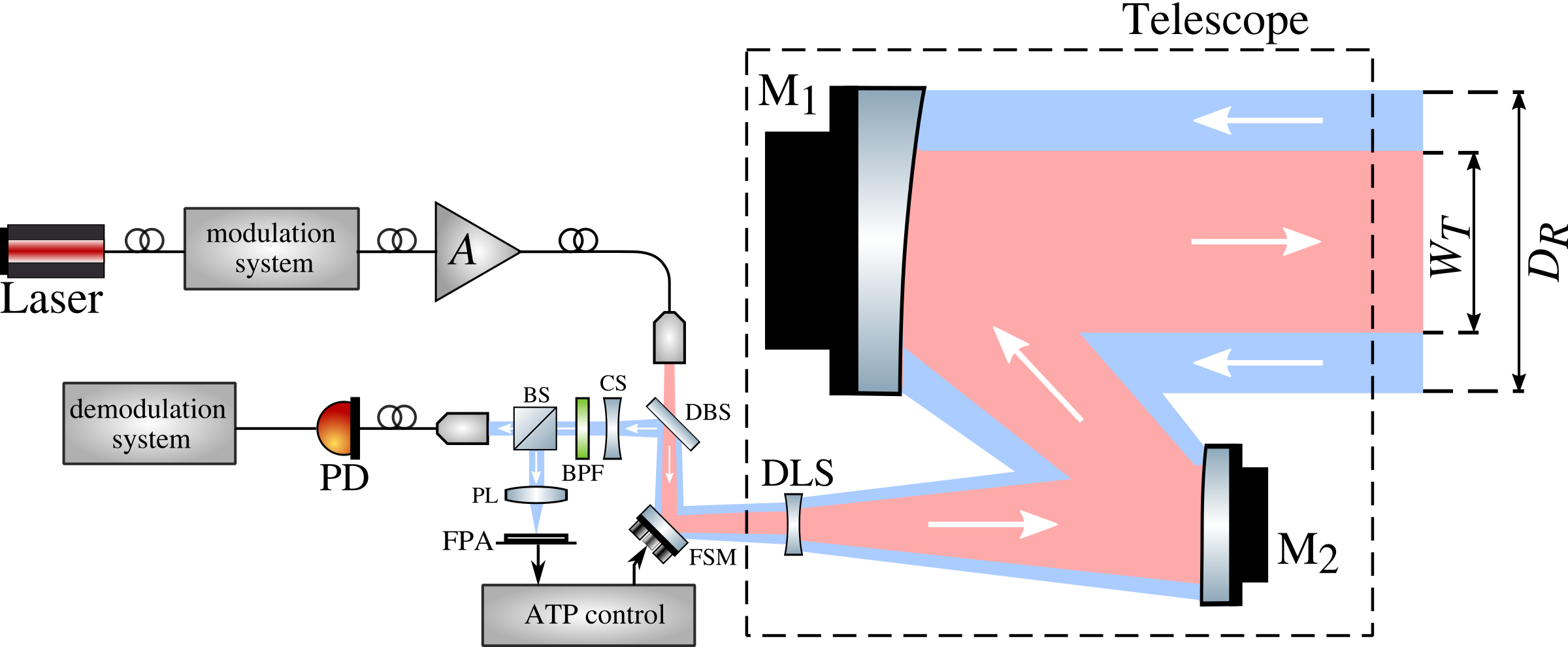}
     \caption{Conceptual optical scheme of a Transmitting and Receiving Unit (TRU) envisioned for the optical link under investigation.}
     \label{fig:TRU_Scheme}
 \end{figure}

\justify
{\color{black}The following subsections establish the link-budget models for the atmospheric feeder, the vacuum relay segments, and the return downlink; the corresponding BER analysis is then used to assess communication performance.}

\subsection{Ground--GEO optical feeder link} 
\label{subsec3}
\justify
The Ground--GEO uplink constitutes the atmospheric feeder segment of the proposed architecture and is therefore the most critical link from the optical-channel perspective. Its average received optical power is evaluated using the Friis transmission formula \cite{cantore2024link} as

\begin{equation}
P_{R_1} = P_{T_0} G_{T_0} G_{R_1} L_{PE_0} L_{Atm}(L_{Bw}L_{Sci}L_{Bs})  L_{FS_{0-1}}
\label{eq:LinkBudget}
\end{equation}
where \emph{\(P_{T_0}\)} is the ground transmitter optical power, $G_{T_0}$ and $G_{R_1}$ are the ground transmitter and GEO receiver (i.e. Sat$_1$) telescope gains, while $L_{PE_0}$ is the pointing error loss and
$L_{Atm}$ represents the total atmospheric attenuation due to molecular absorption, scattering, aerosols, and weather-related effects. The turbulence-induced losses are represented by $L_{Bw}$, $L_{Sci}$, and $L_{Bs}$, corresponding to beam wander, scintillation, and beam spreading effects, respectively. As the emitter and receiver telescopes are assumed to be based on an off-axis two-mirror system, no  loss associated with the obscuration ratio needs to be considered. With this configuration, the telescope gains in the Friss transmission formula are given by \cite{giggenbach2023link, marshall1986received}
\begin{equation}
\begin{split}
G_{T_0} &= \eta_T \left( \frac{32}{\Theta_T^2} \right) \alpha_{t}  \\
G_{R_1} &= \eta_R \left( \frac{\pi D_{R_1}}{\lambda} \right)^{2}
\end{split}
\label{eq:GainTelescope}
\end{equation}
where $\alpha_{t}$ is the truncation parameter which takes into account the non-uniformity of the laser beam profile in transmission, $\Theta_{T}$ is the full transmitting divergence angle \cite{carrasco2020free}, $D_{R_1}$ is the telescope's aperture in reception, $\lambda$ is the operating wavelength, and $\eta_T$ and $\eta_R$ are respectively, the transmission and reception system total efficiency (e.g. coatings, receiver fiber coupling losses, and  detector). In the case of a laser with a Gaussian beam profile, $\alpha_t$ is a function of the ratio $W_T/2w$, where $w$ is the $1/e^2$ radius of the beam at the telescope primary mirror. Increasing this ratio enhances the transmitted power by following an exponential-like law that rapidly saturates. A good trade-off is typically achieved for a ratio of about 1.12, beyond which further increases in the telescope transmitting diameter yield only marginal gains. For this value, the truncation efficiency parameter for the transmitter telescope is 0.91.
The system efficiencies $\eta_T$ and $\eta_R$ account for all optical efficiencies of the components that constitute the TRU, one in transmission mode and the other one in reception mode. In the case of telescopes envisioned with a two-mirror configuration, high-efficiency dielectric multilayer mirrors such as Ta$_2$O$_5$/SiO$_2$ stacks tuned at the operating wavelength are assumed. Such mirrors can easily provide a reflectance of about 0.99 per mirror, resulting in a total telescope efficiency of approximately 0.98. The diverging lens system after the telescope is assumed to be implemented with lenses having high-quality multilayer anti-reflection coatings, making the losses negligible. However, an additional 0.99 of efficiency must be considered for the fast steering mirror, followed by a 0.99 of efficiency given by the dichroic beam-splitter. Thus, the total efficiency of the telescope is estimated to be 0.96. In the receiver system, the signal is filtered by using a narrow-band-pass filter, which is typically obtained by one or more Fabry-Perot cavities implemented with a dielectric multilayer. A realistic in-band transmittance for such filters is around 0.95. An additional 1\% of the signal is taken for the focal plane array, {\color{black}and the remaining optical power is coupled into the receiving fiber and delivered to the photodetector:} a reasonable fiber coupling efficiency is about 0.8 at 1550 nm and 0.6 at 1064 nm \cite{barrios2021link, lim2018single}. In this application, the fiber losses are considered negligible. Therefore, a total transmitting system efficiency of $\eta_T=0.96$ is assumed, while a total receiving efficiency of $\eta_R=0.71$ at 1550 nm and $\eta_R=0.54$ at 1064 nm is considered.\\
Pointing errors are classified into static and dynamic components. Static pointing errors, also referred to as boresight errors, arise from misalignment between the transmitter and the receiver due to mechanical imperfections, orbital perturbations and environmental effects \cite{ciaramella2023designing}. Dynamic pointing errors, referred to as pointing jitter, are also considered. They result from random mechanical vibrations and other time-varying disturbances affecting the pointing stability of the optical terminals. The resulting pointing loss can be expressed as \cite{cantore2024link}
\begin{equation}
L_{PE} =
\exp\left(
-2\frac{\pi^2(W_{T_0}/2)^2}{\lambda^2}\varphi_P^2
\right)
\left(
\frac{(\Theta_T/2)^2}
{(\Theta_T/2)^2+4\sigma_{\mathrm{jitter}}^2}
\right),
\label{eq:L_pe}
\end{equation}
where $\varphi_P$ denotes the static pointing error, which is assumed to be on the order of $\mu$rad thanks to the ATP system. $\sigma_{\mathrm{jitter}}$ represents jitter angle, typically on the order of a few microradians \cite{cantore2024link, yan2018tracking, ninos2023outage}.\\
The atmospheric attenuation term $\tau_{Atm}$ dues to molecular and absorption scattering is estimated by \cite{vasylyev2019satellite}

\begin{equation}
L_{Atm} = \text{exp}\left({-\beta \frac{H_0 \text{sec}(\xi_a)}{1000} \left (1-\exp \left (\frac{-d_r(Z_a)}{H_0 \text{sec}(\xi_0)} \right) \right )}\right)
\label{eq:BeerLaw}
\end{equation}

\justify
where $H_0$ is a scale parameter considered equal to 6600 km \cite{vasylyev2019satellite}. $\xi_0$ and $\xi_a$ are the zenith angles (90$^\circ$ - $\psi$), where the second one takes into consideration the refraction of the atmosphere, while $d_r$ is slant range which accounts the elongation due to atmosphere. Based on \cite{vasylyev2019satellite}, since the elevation angle ($\psi$) of the master satellite is 38$^\circ$, this leads an elongation factor close to 1, so  $d_r$ is given by
\begin{equation}
d_r = d_{atm}sec(\psi)
\label{eq:SlantRange_atm}
\end{equation}

\justify
where $d_{atm}$ is the distance through the atmospheric layer, set to $\mathrm{20}$ km. Finally, $\beta$ is the attenuation coefficient computed using Kruse model \cite{liang2022link}

\begin{equation}
\beta  = \frac{3.91}{V} \left(\frac{\lambda}{550} \right)^{-q}
\label{eq:Fog}
\end{equation}

\justify
where $V$ is the visibility range in km, $\lambda$ the operating wavelength in nm, and $q$ represents the size  distribution of the particles. According to the model, visibility and the parameter $q$ depend on each other, where $q$ is  
$1.6$ for $V = 50$ km (i.e. clear sky), 
$1.3$ for $6 < V < 50$ km (i.e. a sky with increasingly thick of clouds and fog), and 
$0.585\,V^{1/3}$ for $V < 6$ km (i.e. overcast sky).
Compared with RF systems, optical feeder links are more sensitive to adverse weather conditions, such as clouds, fog, rain, or snow, which may temporarily interrupt the Ground--GEO optical link. This limitation can be mitigated by using an RF backup channel with lower data rate, or by deploying a geographically distributed network of optical GSs to increase the probability of clear-sky availability \cite{poulenard2015ground}.
The GEO satellite covers a portion of the Earth's surface that can be estimated as
\begin{equation}
    A=2\pi R_{{\oplus}}^2\left( 1- \cos{\theta}\right)
\end{equation}
which, for the present study (i.e. $\epsilon_0=10^\circ$), corresponds to an area of $\simeq 1.7 \cdot 10^8$ km$^2$. It is therefore possible to deploy multiple GSs within this coverage area and locate them sufficiently far apart, thereby increasing the probability that at least one station will experience clear-sky conditions However, although the GEO orbit covers a large area on the Earth’s surface, the distribution of additional GSs must not simply fall within the projected area. The location must also be chosen with the aim to maximising the link capacity. In \cite{poulenard2015ground} authors suggest to deploy the stations such that the satellite’s elevation angle is at least 30$^\circ$. In this way, losses due to atmospheric attenuation and (as will be seen below) those due to turbulence, together with free-space losses, are reduced. \textcolor{black}{Accordingly, the OGS network is designed to exploit geographical site diversity, with the selection and distribution of ground stations aimed at achieving an overall link availability of at least 99$\%$ \cite{poulenard2015ground, farleycapacity}. For this reason a clear-sky condition is considered, with the atmospheric attenuation due to clear sky.}
\\
Beam propagation through the atmosphere, which is a turbulent medium, requires accounting for three additional sources of loss: scintillation ($L_{Sci}$), beam wandering ($L_{Bw}$), and beam spreading ($L_{Bs}$). All of these effects depend on both the beam size and the turbulence cells, and they become more pronounced when the beam size is comparable to the characteristic size of the turbulence cells. The strength of the turbulence is expressed through the refractive index structure parameter $C_{n}^{2}$ ($\mathrm{m^{-2/3}}$), where for vertical and slant propagation path, it is well described by the Huffnagle-Valley model \cite{cantore2024link}.
\begin{equation}
\begin{split}
C_n^2(h_i) =\;&
0.00594
\left(\frac{v_{\text{wind}}}{27}\right)^2
(10^{-5} h_i)^{10}
\exp\left(-\frac{h_i}{1000}\right)
2.7 \times 10^{-16}
\exp\left(-\frac{h_i}{1500}\right)
\\
&+
C_{n,0}^{2}
\exp\left(-\frac{h_i}{100}\right)
\label{eq:HV}
\end{split}
\end{equation}
where $h_i$ is the altitude expressed in m, $v_{wind}$ is the RMS wind speed, assumed to be 21 $\mathrm{m/s}$, and $C_{n,0}^{2} = 1.7 \cdot 10^{-14}$ $\mathrm{m}^{-2/3}$ is the nominal value of the structure parameter at the sea level. \\ 
{\color{black}
The scintillation index is evaluated using the Gamma--Gamma turbulence model, which accounts for both small- and large-scale irradiance fluctuations.
}
\textcolor{black}{The scintillation attenuation is evaluated by first determining
the normalized irradiance threshold corresponding to the
prescribed outage probability ($\rho_0$), in which \emph{\(P_{R}\)$<$\(P_{min}\)}, and assumed $\rho_0$ = 0.01 \cite{perlot2007evaluation, ntanos2021leo}}

\begin{equation}
\begin{aligned}
\rho_0
&= \int_0^{h_{I,\mathrm{out}}} f_{h_I}(h_I)\,\mathrm{d}h_I\\
&= \frac{2(\alpha\beta)^{(\alpha+\beta)/2}}
{\Gamma(\alpha)\Gamma(\beta)}
\int_0^{h_{I,\mathrm{out}}}
h_I^{(\alpha+\beta)/2-1}
K_{\alpha-\beta}\left(2\sqrt{\alpha\beta h_I}\right)
\,\mathrm{d}h_I.
\end{aligned}
\label{eq:outage_probability}
\end{equation}

\justify
\textcolor{black}{where $f_{hI}(h_I)$ denotes the probability density function (PDF) of the normalized irradiance, while the corresponding scintillation loss is then obtained as}

\begin{equation}
L_{\mathrm{Sci}}(\rho_0)
= 10\log_{10}\left(I_{\mathrm{out}}(\rho_0)\right)
\label{eq:scintillation_loss}
\end{equation}

\justify
\textcolor{black}{In this way the irradiance threshold $I_{\mathrm{out}}$ is numerically
determined by solving the integral Equation
\ref{eq:outage_probability}.}
\textcolor{black}{
Nevertheless, for link-design calculations requiring repeated evaluations, an explicit approximation to the same threshold can be obtained by applying the first-order Cornish--Fisher expansion~\cite{hall1992bootstrap} to the log-irradiance $Z=\ln h_I$, avoiding repeated numerical inversion of the Gamma--Gamma CDF.
For normalized Gamma--Gamma irradiance, $h_I=XY$, and $X$ and $Y$ are independent unit-mean Gamma random variables with shape parameters $\alpha$ and $\beta$. The first three cumulants of $Z$ follow directly from its cumulant-generating function:
\begin{equation}
\begin{aligned}
K_Z(t)&=\ln\Gamma(\alpha+t)+\ln\Gamma(\beta+t)\\
&\quad-\ln\Gamma(\alpha)-\ln\Gamma(\beta)-t\ln(\alpha\beta),\\
\mu_Z&=\psi(\alpha)+\psi(\beta)-\ln(\alpha\beta),\\
\sigma_Z^2&=\psi_1(\alpha)+\psi_1(\beta),\\
\kappa_{3,Z}&=\psi_2(\alpha)+\psi_2(\beta),
\end{aligned}
\label{eq:GG_CF3_cumulants}
\end{equation}
where $\psi$, $\psi_1$, and $\psi_2$ denote the di-, tri-, and second-order polygamma functions, respectively. Writing $z_{\rho_0}=\Phi^{-1}(\rho_0)$, with $\Phi$ the standard normal CDF, gives the explicit approximate irradiance threshold}

\begin{equation}
\displaystyle
h_{I,\mathrm{out}}^{\mathrm{CF3}}(\rho_0)=
\exp\!\left[\mu_Z+\sigma_Z z_{\rho_0}
+\frac{\kappa_{3,Z}}{6\sigma_Z^2}(z_{\rho_0}^2-1)\right].
\label{eq:GG_CF3_quantile}
\end{equation}

\justify
\textcolor{black}{
The corresponding scintillation term in the logarithmic link budget is $L_{\mathrm{Sci}}^{\mathrm{CF3}}=10\log_{10}(h_{I,\mathrm{out}}^{\mathrm{CF3}})$ dB; in a linear link-budget equation the multiplicative factor is $h_{I,\mathrm{out}}^{\mathrm{CF3}}$ itself. Equation~\ref{eq:GG_CF3_quantile} involves no numerical CDF inversion or fitted coefficients and remains well-defined for $\alpha,\beta>0$. It is worth noting that lognormal approximations are commonly employed in the literature \cite{cantore2024link, barrios2021link} to estimate scintillation-induced fading losses, even when the underlying turbulence is described by a different statistical model. In contrast, the present formulation is derived directly from the cumulants of the Gamma–Gamma distribution adopted in this study, thereby providing a distribution-specific approximation of its lower-tail behavior. In particular, the third-order cumulant correction accounts for the skewness of the log-irradiance distribution, which is neglected in the conventional lognormal approximation.
}
\\
The parameters $\alpha$ and $\beta$ describe the effective number of large- and small-scale turbulence eddies, respectively \cite{andrews2005laser}, and are obtained as

\begin{equation}
\begin{aligned}
\alpha &= \left [ \exp\!\left(
0.49\,\sigma_R^2
\left(1 + 0.56\,(1+\Theta)\,\sigma_R^{12/5}\right)^{-7/6}
\right)  -1 \right]^{-1} \\
\beta &= \left [ \exp\!\left(
0.51\,\sigma_R^2
\left(1 + 0.69\sigma_R^{12/5}\right)^{-5/6}
\right)  -1 \right]^{-1}
\end{aligned}
\label{eq:AlphaBeta}
\end{equation}

\justify
\textcolor{black}{while the corresponding scintillation index is given by}
\begin{equation}
\text{$\displaystyle
\sigma^{2}_{I} =
\frac{1}{\alpha} +
\frac{1}{\beta} +
\frac{1}{\alpha\beta}
$}
\label{eq:sigmaI}
\end{equation}

\justify
Here, $\Theta$ accounts for the wavefront type, with $\Theta \neq 0$ for collimated gaussian beams in the uplink segment, and $\Theta=1$ for plane waves in the downlink \cite{andrews2005laser, shan2019scintillation}. $\sigma_R^2$ is the Rytov variance, which characterize the intensity of the scintillation, \textcolor{black}{and for the uplink case is given by \cite{andrews2005laser}}

\begin{equation}
\begin{aligned}
\sigma_R^2 ={}& 8.70\,k^{7/6}\sec^{11/6}(\zeta)
(d_{\mathrm{}}-h_{\mathrm{GS}})^{5/6} \\
&\times \operatorname{Re}\left\{
\int_{h_{\mathrm{GS}}}^{d_{\mathrm{}}}
C_n^2(h)\,\xi(h)^{5/6}
\left[
\Lambda\xi(h)+i\left(1-\overline{\Theta}\xi(h)\right)
\right]^{5/6}
\,\mathrm{d}h
\right.\\
&\qquad\left.
-\int_{h_{\mathrm{GS}}}^{d_{\mathrm{}}}
C_n^2(h)\Lambda^{5/6}\xi(h)^{5/3}
\,\mathrm{d}h
\right\},
\\[3pt]
\xi(h)={}&1-\frac{h-h_{\mathrm{GS}}}{d_{\mathrm{}}-h_{\mathrm{GS}}},
\\[3pt]
&\Lambda_0=\frac{2d_{\mathrm{}}}{kw_0^2},\quad
\Theta_0=1,\quad
\Lambda=\frac{\Lambda_0}{\Lambda_0^2+\Theta_0^2},\quad
\Theta=\frac{\Theta_0}{\Theta_0^2+\Lambda_0^2},\quad
\overline{\Theta}=1-\Theta.
\end{aligned}
\label{Eq:Rytov}
\end{equation}


\justify
where $k$ is the optical wavenumber, $h_{GS}$ is the GS altitude in meters, $\xi=90^\circ - \psi$ is the satellite zenith angle, and $d_{atm}$ is the propagation distance through the turbulence medium, set to $\mathrm{20}$ km for vertical propagation. \textcolor{black}{$\Lambda_0, \Theta_0, \Lambda, \Theta$ are respectively the input and output beam parameters, while $\overline{\Theta}$ is the complementary parameter \cite{andrews2005laser}.}\\
The beam spreading losses are given \cite{cantore2023accurate}
\begin{equation}
L_{Bs}  =  \left[ 1+ \left(\frac{W_{T_{0}}}{r_{0}} \right)^{5/3} \right]^{-6/5}
\label{eq:L_SP}
\end{equation}
where $r_{0}$ is the uplink-\emph{Fried} parameter \cite{cantore2023accurate}
 \begin{equation}
 r_{0} = \left [ 0.423 \sec(\xi) \  k^{2}  \int_{h_{GS}}^{d} {C_{n}^{2}} \left (1-\frac{h-h_{GS}}{d-h_{GS}} \right)^{5/3} dh \right]^{-3/5}
 \label{eq:Fried}
 \end{equation}
Finally, the loss associated to the beam wander is given by \cite{barrios2021link}
\begin{equation}
L_{Bw} \approx \text{exp}(-G_{T_{0}} \  \sigma_{\theta_{Bw}}^{2})
\label{eq:L_Bw}
\end{equation}
where $G_{T0}$ is the gain of the transmitter telescope, and $\mathrm{\sigma_{\theta_{Bw}}}$ is the rms--angular beam wander displacement expressed in rad, given by \cite{sanchez2025irs}
\begin{equation}
\sigma_{\theta_{Bw}} = \frac{\sqrt{ 0.54 \cdot (H - h_{GS})^{2} \sec^{2}(\xi) \left( \frac{\lambda}{W_{T_{0}}} \right)^{2} \left( \frac{W_{T_{0}}}{r_{0}} \right)^{5/3} \left( 1 - \left( \frac{C_r^2 \left( W_{T_{0}} / 2r_{0} \right)^2}{1 + C_r^2 \left( W_{T_{0}} / 2r_{0} \right)^2} \right)^{1/6} \right)}} {d_{slant}}
\label{eq:theta_Bw}
\end{equation}
with the scaling constant \emph{\(C_{r}\)} between $1$ and $2\pi$ \cite{andrews2006strehl}, $H$ the height of the satellite above the Earth's surface, and \(d_{slant}\) the slant distance traveled by the beam, given by Equation \ref{eq:SlantRange}  \cite{cantore2024link}.
\begin{equation}
d_{slant} = \sqrt{r_{\mathrm{GEO}}^{2} - \left( R_{\mathrm{Earth}} + h_{\mathrm{GS}} \right)^{2} \cos^{2}(\psi)} 
- \left( R_{\mathrm{Earth}} + h_{\mathrm{GS}} \right) \sin(\psi)
\label{eq:SlantRange}
\end{equation}
For the uplink margin budget, an effective transmitted optical power of \textcolor{black}{60} W and a receiver telescope diameter of $D_{R_1}=0.6$ m are assumed \cite{kihm2022development}, with the remaining parameters listed in Table~\ref{tab:Assumptions}. Although 0.6 m class optical terminals are not yet commercial off-the-shelf products \cite{carrasco2020free, tesat_products, giorgi2019advanced}, they are consistent with the expected evolution of high-capacity optical networks. In particular, current GEO terminal developments consider optical apertures of up to 50 cm \cite{charrat2025optical}, while the HydRON preliminary system design adopts a 40 cm satellite optical head \cite{acar2023hydron}. Furthermore, Earth--Moon and Ground--GEO link studies have considered transmitter apertures in the 40--50 cm class range \cite{ciaramella2023designing, charrat2025optical, muff2023optical, xu2025ground}.
Thermo-mechanical stability remains a GEO design driver, but space-telescope heritage and lightweight thermal-control solutions make this aperture a plausible evolutionary target \cite{li2020thermal, zhang2021orbit, yang2025thermal, robichaud2012silicon}. 
\\

\begin{table}[H]
 \centering
 \begin{tabular}{ |c|c|c|  }  
 \cline{2-3}
  \hline
 \bfseries Parameters & \bfseries Symbol &  \bfseries Value   \\
  \hline
  Ground Station Location ($^\circ$) & $\phi, \Lambda$ & 45$^\circ$N, 11$^\circ$E \\
  Ground Station altitude (m) & $h_{GS}$ &  25 \\
  Ground emitted power (W) & $P_{T0}$ & 60 \\
  Space Receiver Diameter (m) & $D_{Ri}$ & 0.6 \\
  Ground and Moon Receiver Diameter (m) \cite{maillard2021moon, hu2018rapid} & $D_{Rj}$ & 1.5 \\
  Wind speed (m/s) & v & 21 \\
  Clear sky scenario (km) & V & 50 \\
  Boresight accuracy ($\mu$rad) & $\varphi_{P}$ & 1-3 \\
  RMS jitter angle ($\mu$rad) & $\sigma_{jitter}$ & 0.5 \\
  Scaling Constant & $C_r$ & 2$\pi$ \\
  Atmosphere vertical layer length (km) & $d_{atm}$ & 20 \\
  Turbulence vertical layer length (km) & $d$ & 20 \\
  Outage Probability \cite{perlot2007evaluation, ntanos2021leo} & $\rho_0$ & 0.01 \\
  Data Rate (Gbps) & $R$ & 1 \\ 
  Receiver Sensitivity (photons/bit) & $N_b$ & 255 \\
   \hline
 \end{tabular}
 \caption{Main assumptions for link budget estimation.}
 \label{tab:Assumptions}
\end{table}

\subsection{Vacuum relay links: inter-satellite and GEO--Moon segments}
\label{subsec4}
\justify
Once the optical signal has reached the GEO constellation, the remaining relay segments propagate essentially in vacuum. Therefore, unlike the Ground--GEO feeder link, these links are not affected by atmospheric attenuation, scintillation, beam spreading, or beam wander. Their performance are mainly governed by free-space diffraction loss, telescope gains and residual pointing errors.
Accordingly, the Friis transmission formula reduces to

\begin{equation}
P_{R_j} = P_{T_i} G_{T_i} G_{R_j} L_{Pe_i} L_{FS_{i-j}}
\label{eq:LinkBudget_simplify}
\end{equation}
where the suffixes $i$ and $j$ denote the transmitting and receiving nodes, respectively. They take values 1, 2, or 3 for the GEO satellites, and 4 for the lunar surface station. Each GEO satellite is assumed to include a laser source and a low-noise optical amplifier, providing an output optical power of 3 W (35.0 dBm). The receiver aperture is set to $D_{R_i}=0.6$ m for the GEO satellites and $D_{R_4}=1.5$ m for the lunar terminal.

\subsection{Moon--GEO--Earth downlink}
\label{subsec5}
\justify
The downlink from the lunar surface to the GS follows the reverse relay path, but the propagation impairments are not fully symmetric with respect to the uplink. The first two segments, Moon--Sat$_{2,3}$ and Sat$_{2,3}$--Sat$_1$, are the vacuum counterparts of the uplink relay links. Therefore, they are governed by free-space loss, telescope gains, and pointing errors, with the transmitting and receiving roles of the telescopes exchanged. Since all TRU telescopes are assumed to be identical, the receiving aperture remains $D_{R_i}=0.6$ m for the GEO satellites. Similarly, the equivalent transmitting diameters used in the reversed relay links are kept equal to those optimized for the Earth--Moon direction.
For the Moon--GEO segment, an effective lunar transmitter optical power of 10 W (40 dBm) is assumed, reflecting a conservative power budget for the early mission phase, when resources available at the lunar surface may be limited.
The final segment, from GEO to Earth, is affected by atmospheric propagation, but its turbulence behavior differs from that of the Ground--GEO uplink. In the downlink, the beam first propagates over a long distance in vacuum and reaches the turbulent atmospheric layers only near the receiver plane. Consequently, the beam diameter is already much larger than the characteristic size of the turbulence cells, which reduces the impact of turbulence-induced spreading and beam wander and can be considered negligible. Scintillation remains relevant and is therefore retained in the link-budget expression, but it is less severe than in the uplink segment.
The Friis equation becomes \cite{barrios2021link, andrews2005laser}
\begin{equation}
P_{R_i} = P_{T_j} G_{T_j} G_{R_i} L_{PE_j} \tau_{Atm} L_{Sci}  L_{FS_{j-i}}
\label{eq:LinkBudget_downlink}
\end{equation}
where the indices follow the same convention as in the previous subsection. The scintillation loss is still evaluated using Equation \ref{eq:GG_CF3_quantile}, although the scintillation index and Rytov variance are computed with the downlink expressions \cite{andrews2005laser}
\begin{equation}
    \sigma^{2}_{I}  = \text{exp}\left( \frac{0.49 \sigma^{2}_{R}}{(1+1.11\sigma^{12/5}_{R})^{7/6}} + \frac{0.51\sigma^{2}_{R}}{(1+0.69\sigma^{12/5}_{R})^{5/6}} \right) -1
\label{eq:sigmaI_downlink}
\end{equation}
and
\begin{equation}
 \sigma^{2}_{R}  = 2.25k^{7/6} (L - h_{GS})^{5/6} \sec^{11/6}(\xi) \  \ \int_{h_{GS}}^{d} {C_{n}^{2}} \left(\frac{h-h_{GS}}{L-h_{GS}} \right)^{5/6} dh
 \label{eq:Rytov_downlink}
 \end{equation}

 \subsection{Bit Error Rate Analysis}
\label{subsec6}
\justify
The communication performance of the proposed Earth--Moon optical relay architecture is evaluated in terms of signal-to-noise ratio (SNR) and bit error rate (BER) for both uplink and downlink propagation. The BER analysis translates the received optical power obtained in the previous link-budget subsections into an electrical performance metric at the photodetector output.
A non-return-to-zero on--off keying (NRZ-OOK) modulation format is assumed, together with an intensity-modulation/direct-detection (IM/DD) receiver architecture \cite{yang2014free}. This choice is motivated by the simplicity of OOK, its limited implementation complexity and its widespread use in optical wireless communication systems \cite{yang2014free, lim2020performance, li2016investigation, giggenbach2022free}.
Moreover, OOK provides a direct relationship between received optical power and BER, making it suitable for a first-order system-level feasibility assessment of the proposed relay architecture.
{\color{black}The NRZ-OOK results provide a reference for assessing uncoded link performance with a simple modulation format, since Since it is not the
most spectrally or power-efficient optical modulation format, so its adoption provides
a conservative performance benchmark \cite{viswanath2015analysis}. Alternative modulation formats may offer different spectral-efficiency and receiver-sensitivity trade-offs, while forward error correction (FEC) can reduce the residual error rate at the expense of coding overhead and implementation complexity.}
\textcolor{black}{The data rate is set to 1~Gbps, which lies within the operational range of this modulation format~\cite{lim2020performance} \textcolor{red}, and is consistent with the capabilities demonstrated by existing GEO-to-ground optical links \cite{saucke2021characterisation}. Furthermore, this value exceeds the 622~Mbps lunar downlink demonstrated by NASA's Lunar Laser Communication Demonstration (LLCD) \cite{boroson2014lunar}}. 
\\
The receiver is modelled as an avalanche photodiode (APD) followed by a transimpedance amplifier (TIA), allowing the received optical signal to be converted into an electrical current while improving sensitivity. Since the different propagation segments exhibit different received power levels, the APD multiplication factor (M) is optimized for each segment. In particular, M is selected by maximizing the electrical SNR, to minimize the uncoded BER before the application of forward error correction (FEC) \cite{poulenard2019forward}, while avoiding excessive noise amplification. 
The main detector parameters are derived from space-qualified detector specifications and from device-level simulations reported in previous studies~\cite{uci_avalanche_pd_notes, farnell_apd, osi_apx_ng0002apd, ferraro2016impact, giggenbach2022free, guo2025avalanche, veitch2025sensitivity}. They are summarized in Table~\ref{tab:Detector}.

\begin{table}[H]
 \centering
 \begin{tabular}{ |c|c|c|  }  
 \cline{2-3}
  \hline
 \bfseries Parameters & \bfseries Symbol &  \bfseries Value   \\
  \hline
  Responsivity (A/W) @1064 nm & $\mathscr{R}$   & 0.75 \\
  Responsivity (A/W) @1550 nm & $\mathscr{R}$   & 0.95 \\
  Multiplication factor & M & 1-10 \\
  Electron hole generation & $k_A$ &  0.45 \\
  Dark Current (nA) & $i_D$   & 1 \\
  Capacitance (pF) & C & 1 \\
  Bandwidth (GHz) & $\Delta$f  & 0.7  \\
  Input-current noise density (pA/$\sqrt{Hz}$) & $i_N$ & 1 \\
  Input-voltage noise density (nV/$\sqrt{Hz}$) & $v_N$ & 0.1 \\
  Average Temperature (K) & T & 298 \\
  Load Resistance ($\Omega$) & $R_L$ & 150 \\

 \hline
 \end{tabular}
 \caption{Main parameters of the simulated detector.}
 \label{tab:Detector}
\end{table}

\justify
Based on these parameters, for an IM/DD OOK link, the electrical SNR at the APD/TIA output and the corresponding theoretical BER in the absence of fading are computed using Equation~\ref{eq:SNR} and Equation~\ref{eq:BER}, respectively \cite{ giggenbach2022free, ghassemlooy2019optical, achtenberg2025comparative}.

\begin{equation}
  \mathrm{SNR} = \frac{(M \ P_R \ \mathscr{R} h)^2}{(2q F_A M^2(P_R \ \mathscr{R}+I_{dark}) \ + i_N^2 + (\frac{v_N}{R_{L}})^2 )\Delta f + \frac{4 k_B T \Delta f}{R_{L}}} = \mathrm{SNR}_0 h^2
 \label{eq:SNR}
\end{equation}

\begin{equation}
 \mathrm{BER_{OOK-NRZ}} = \frac{1}{2}\operatorname{erfc} \left (\frac{\sqrt{ \mathrm{SNR_0}}}{2\sqrt{2}} \right)
 \label{eq:BER}
\end{equation}
\justify
In Equation~\ref{eq:SNR}, $\mathrm{SNR_0}$ denotes the nominal electrical SNR obtained from the average received optical power in the absence of stochastic channel fluctuations ($h$). $h$ represents the composite fading coefficient associated with deterministic and atmospheric turbulence and pointing fluctuations, defined as

\begin{equation}
 h = h_{atm}h_Ih_p
\label{eq:fading}
\end{equation}

\justify
where $h_{atm}$ is the loss due to the atmosphere, $h_I$ refers to the effects of atmospheric turbulence scintillation, while $h_p$ accounts for pointing errors (boresight, jitter and wandering); instead, in vacuum propagation, the total channel fading becomes equal to $h_p$.
\\
{\color{black}The statistical performance analysis complements the deterministic link budget by evaluating the mean BER through analytical averaging over the composite fading distribution, accounting for turbulence-induced scintillation and pointing errors.} This leads to Equation~\ref{eq:BER_turbulence}, where $f_h(h)$ is the composite probability density function of the channel fading coefficient, given by Equation \ref{eq:compositePDF} \cite{yang2014free}.

 \begin{equation}
 \langle \mathrm{BER} \rangle = \frac{1}{2} \int_{0}^{\infty} f_h(h)\, \operatorname{erfc}\!\left(\frac{\sqrt{\langle  \mathrm{SNR_0} \rangle}h}{2\sqrt{2}}\right) \, dh
 \label{eq:BER_turbulence}
 \end{equation}

\begin{equation}
\begin{aligned}
f_h(h)
&= \int f_{h|h_I}(h \mid h_I) f_{h_I}(h_I) dh_I \
&= \int \frac{1}{h_I h_{atm}}
f_{h_p}\left(\frac{h}{h_I h_{atm}}\right)
f_{h_I}(h_I) dh_I .
\end{aligned}
\label{eq:compositePDF}
\end{equation}

\justify
The turbulence-induced irradiance fluctuations are modelled through the Gamma-Gamma distribution $f_{h_I}(h_I)$ in Equation~\ref{eq:p_I}

\begin{equation}
f_{h_I}(h_I) =
\frac{
2(\alpha\beta)^{(\alpha+\beta)/2}
(h_I)^{(\alpha+\beta)/2-1}
}{
\Gamma(\alpha)\Gamma(\beta)
}
K_{\alpha-\beta}\left(
2\sqrt{\alpha\beta h_I}
\right), \ h_I \geq 0
\label{eq:p_I}
\end{equation}

\justify
where $\Gamma(\cdot)$ denotes the Gamma function, whereas $K_{\alpha-\beta}(\cdot)$ is the modified Bessel function of the second kind, while $\alpha$ and $\beta$ are the effective number of large- and small-scale turbulence eddies.\\
Pointing errors, including boresight, jitter, and turbulence-induced beam wandering, are described by the PDF $f_h(hp)$ in Equation~\ref{eq:PDF_pointing} \cite{lyras2025feasibility, hemmati2020near, yi2015free}.

\begin{equation}
\begin{aligned}
f_h(h_p)  &= \rho h_p^{\rho-1} \exp{(-s^2/2\sigma_s^2)} \, I_0 \left( \frac{s}{\sigma_s^2} \sqrt{\frac{-w_{z,eq}^2\ln{(1/h_p)}}{2}} \right) , \ 0 \leq h_p \le 1 \\
s &= d_{Slant} \, \varphi_p \\
\sigma^2_{s} &= d_{Slant}^2 \, (\sigma_{jitter}^2 + \sigma_{\theta_{Bw}}^2)
\end{aligned}
\label{eq:PDF_pointing}
\end{equation}

\justify
where $s$ and $\sigma^2_{s}$ denote the boresight and jitter-turbulence induced beam wander displacements at the receiver plane, respectively \cite{el2021performance}. $I_0$ is the modified Bessel function of the first kind of order zero. The parameter $\rho$ accounts for the combined effect of jitter and turbulence-induced beam wandering, and is given by~\cite{sanchez2025irs, yang2014free}.

\begin{equation}
\rho  = \left(\frac{w_{z,eq}^2}{4\sigma_s^2} \right)
\label{eq:Rho}
\end{equation}

\justify
where, the term $w_{z,\mathrm{eq}}$ denotes the equivalent beam radius at the receiver aperture, defined as $w_{z,\mathrm{eq}}^2=w_z^2\sqrt{\pi}\operatorname{erf}(v)/(2v\exp(-v^2))$, with $v=\sqrt{\pi/2}(D_{\mathrm{Rec}}/2)/w_z$, where $w_z$ is the beam radius at the receiver plane.\\
Nevertheless, in the case of the upstream segment --GS to \mbox{$Sat_1$}--, the beam will experience a stronger spreading due to turbulence. In this case, the beam radius at the receiver will be larger than the one expected under ideal free-space conditions (\mbox{$w_{\mathrm{eff,uplink}} > w_z$}), and it is given through
\cite{andrews2005laser}

\begin{equation}
\begin{aligned}
w_{\mathrm{eff,uplink}}^{2}
&= w_{\mathrm{LT}}^{2}
- \left(\sigma_{\theta_{Bw}} \, d_{\mathrm{slant}}\right)^{2} \\[2pt]
&= \left[
\frac{W_{T0}}{2}
\left(
1 + \left(\frac{2\sqrt{2}\,W_{\mathrm{T0}}}{r_{0,uplink}}\right)^{5/3}
\right)^{3/5}
\right]^{2}
- \, \left(\sigma_{\theta_{Bw}} \, d_{\mathrm{slant}}\right)^{2}
\end{aligned}
\label{eq:Wzturb}
\end{equation}

\justify
where $w_{LT}$ is the long term beam radius. In the downstream segment -Sat$_1$ to GS-, this effect is less significant: the beam expands mainly in free space and passes through the more intense turbulence layers near the receiver plane, thus reducing the overall impact of turbulent spreading. Instead, in the intersatellite and Sat$_i-$Moon segments, $h_{h_I}(h_I)$ and $\theta_{Bw}$ are not considered, while in {\color{black}the final downlink segment (Sat$_1$ to GS)}, only $\theta_{Bw}$ is not considered.
\\
Finally, the  BER expression accounting jointly for turbulence scintillation and pointing errors is given by Equation~\ref{eq:BER_f}, by combining Equations \ref{eq:BER_turbulence}-\ref{eq:compositePDF}, while the BER equation for the {\color{black}free-space propagation} is given by Equation \ref{eq:BER_freespace} \cite{zhu2024average}.

\begin{equation}
\begin{split}
\langle \mathrm{BER} \rangle
= \frac{1}{2}
\int_{0}^{\infty}
\operatorname{erfc}\!\left(
\frac{\sqrt{\mathrm{SNR_0}} h}{2\sqrt{2}}
\right)
\Bigg[
\int_{\frac{h}{h_{atm}}}^{\infty}
\frac{2(\alpha\beta)^{\frac{\alpha+\beta}{2}}}{\Gamma(\alpha)\Gamma(\beta)}
\frac{\rho\, e^{-\frac{s^2}{2\sigma_s^2}}}{h_{atm} h_I}
\left(\frac{h}{h_{atm} h_I}\right)^{\rho-1}
\\
\times
I_0\!\left(
\frac{s}{\sigma_s}
\sqrt{
-\frac{w_{z,eq}^2}{2}
\ln\!\left(\frac{h}{h_{atm} h_I}\right)
}
\right) h_I^{\frac{\alpha+\beta}{2}-1}
K_{\alpha-\beta}\!\left(2\sqrt{\alpha\beta h_I}\right)
\, dh_I dh
\Bigg]
\end{split}
\label{eq:BER_f}
\end{equation}


\begin{equation}
\begin{split}
\langle \mathrm{BER} \rangle
=&\,
\frac{\rho}{2}
\exp\!\left(-\frac{s^2}{2\sigma_s^2}\right)
\int_{0}^{1}
\operatorname{erfc}
\!\left(
\frac{\sqrt{\mathrm{SNR_0}\,}h_p}{2\sqrt{2}}
\right)
h_p^{\rho-1}
I_0\!\left(
\frac{s}{\sigma_s}
\sqrt{-\frac{w_{z,\mathrm{eq}}^2}{2}\ln (1/h_p)}
\right)
\,dh_p
\end{split}
\label{eq:BER_freespace}
\end{equation}

\justify
\textcolor{black}{Unlike the formulation reported in \cite{yang2014free}, which is valid only under specific conditions, Equation \ref{eq:BER_f} is generally applicable and does not rely on any particular assumptions regarding the considered scenario. Furthermore,}
the current BER analysis neglects aperture-averaging effects associated with the finite size of the receiver aperture, thereby providing a conservative assessment of the atmospheric feeder link performance \cite{khalighi2009fading}. A more comprehensive framework would require jointly modelling aperture averaging, turbulence-induced beam spreading and pointing losses.

\section{System Performance Analysis}
\justify
{\color{black}The segment-wise models are used here to identify the principal design parameters governing received power and BER along the proposed GEO-relayed Earth--Moon route.} The analysis focuses on two distinct regimes: the atmospheric Ground--GEO feeder link, where turbulence and pointing jointly determine the received power and BER, and the vacuum relay segments, where residual pointing errors dominate over atmospheric impairments. This distinction leads to different transmitter-aperture design criteria.
In the atmospheric feeder link, increasing the transmitter diameter improves the optical gain but also modifies turbulence-induced spreading and pointing sensitivity. In the vacuum relay links, by contrast, increasing the transmitter aperture reduces the beam divergence but makes the link more sensitive to boresight and jitter errors. Therefore, transmitter-aperture optimization and ATP performance must be analysed separately for the atmospheric and vacuum propagation segments.
From an operational perspective, the Ground--GEO feeder link benefits from GSs located at high altitude, under stable clear-sky conditions, and with sufficiently high elevation angles. These conditions reduce the atmospheric path length and mitigate attenuation and turbulence effects. However, practical constraints, such as access to high-capacity terrestrial fiber infrastructure and continuous operational availability, must also be considered.

\subsection{GS-Sat$_1$ segment}
\begin{figure}[H] 
    \centering
    \includegraphics[width = 1\textwidth]{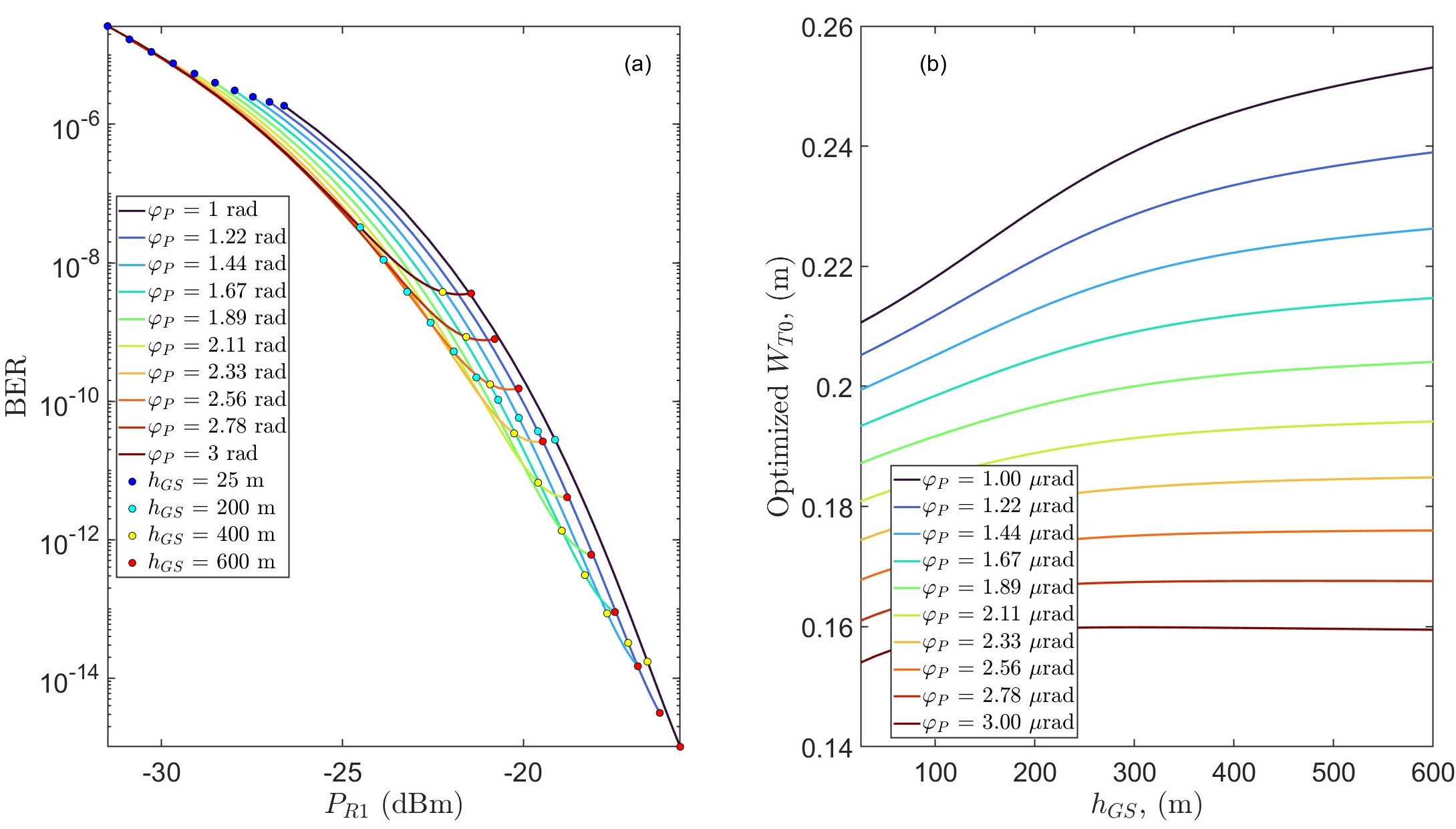}
    \caption{Case $\lambda$ = 1064 nm. (a) $P_{R1}$, BER vs GS altitude ($h_{GS}$) and boresight accuracy ($\varphi_P$). (b) Emitter diameter ($W_{T0}$) vs $h_{GS}$ and variation in Scintillation Loss ($L_{Sci}$).}
    \label{fig:Trend}
\end{figure}

\begin{figure}[H] 
    \centering
    \includegraphics[width = 1\textwidth]{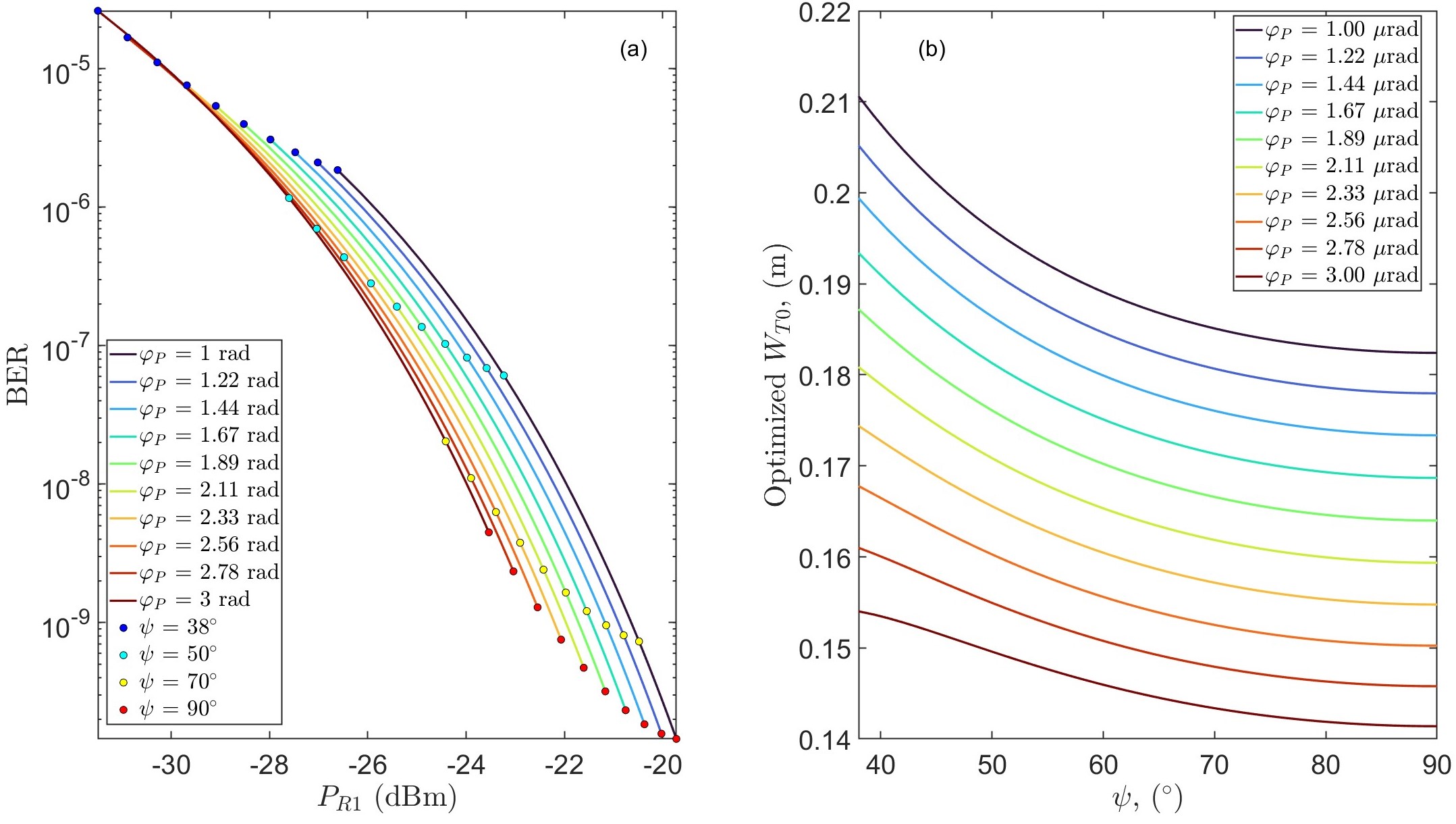}
    \caption{Case $\lambda$ = 1064 nm. (a) $P_{R1}$, BER vs elevation angle ($\psi$) and boresight accuracy ($\varphi_P$). (b) Emitter diameter ($W_{T0}$) vs $\psi$ and variation in Scintillation Loss ($L_{Sci}$).}
    \label{fig:Elevation_1}
\end{figure}

\justify
For the Ground--GEO feeder link, the system performance is mainly governed by the choice of operating wavelength and ground-transmitter equivalent aperture. The wavelength affects free-space attenuation, atmospheric transmission, turbulence-induced losses, telescope gains and detector responsivity. The equivalent transmitting diameter $W_{T0}$ controls the trade-off between optical gain and beam divergence: increasing $W_{T0}$ improves transmitter gain and beam collimation but also increases sensitivity to pointing errors and turbulence-induced spreading, wander and scintillation.
Therefore, $W_{T0}$ must be optimized by jointly considering transmitter gain, mechanical pointing losses, and turbulence losses. In this optimization, the boresight error and pointing jitter are set to $1~\mu$rad and $0.5~\mu$rad, respectively, while the scaling constant is fixed to $C_r=2\pi$ for both wavelengths. A clear-sky atmospheric condition is assumed. Although Equations \ref{eq:sigmaI}-\ref{eq:L_Bw} are formally derived under tracked-beam assumptions~\cite{andrews2005laser}, the associated beam wander loss is retained in the optimization as a conservative margin term. \\
The optimal emitter diameter was obtained by differentiating Equation~\ref{eq:LinkBudget} with respect to the transmitter divergence angle ($\Theta_T$) and setting the derivative to zero. The corresponding transmitter aperture then follows from the wavelength-dependent diffraction-limited relation.
\textcolor{black}{For the first uplink segment, the optimization returns an equivalent transmitter diameter of $W_{T0}=0.21$~m for \mbox{$\lambda=1064$~nm} and $W_{T0}=0.27$~m for $\lambda=1550$~nm}. \\
The location of the GS, in terms of both latitude and altitude above sea level, has a significant impact on the Ground--GEO feeder performance. For an equatorial GEO relay, higher GS altitude ($h_{GS}$) plays an important role: increasing $h_{GS}$ reduces the portion of the optical path affected by the strongest near-ground turbulence layers.  \textcolor{black}{Since the refractive-index structure parameter $C_n^2$ decreases with altitude, raising the GS reduces the turbulence contribution integrated along the slant path. This mitigates turbulence-induced beam spreading, beam wander and scintillation, reducing the overall turbulence penalty}.
Moreover, lower GS latitudes lead to higher satellite elevation angles, reducing the atmospheric path length and consequently, the attenuation and turbulence-induced losses. 
\\
Figure \ref{fig:Trend}a shows the received optical power $P_{R1}$ and BER as a function of $h_{GS}$ for different boresight pointing errors, ranging from 1 to 3~$\mu$rad, with the pointing jitter fixed at 0.5~$\mu$rad.  
\textcolor{black}{The transmitter input power ($P_{\mathrm{T0}}$) is kept constant at 60~W throughout the simulations}.
Figure \ref{fig:Trend}b reports instead the corresponding optimized transmitter diameter $W_{T0}$. The GS is assumed to be located at $45^\circ$N and $11^\circ$E, with a maximum altitude of 600~m imposed by geographical constraints. The transmitter diameter $W_{T0}$ is re-optimized at each altitude, assuming that wide-aperture ground transmitters do not impose the same accommodation constraints as spaceborne terminals. \\
The combined effect of satellite elevation angle and boresight error is shown in Figure \ref{fig:Elevation_1}, where the minimum elevation angle considered is $38^\circ$. \\
In both Figure \ref{fig:Trend} and Figure \ref{fig:Elevation_1}, the reported received power is evaluated before APD multiplication factor (M) and \textcolor{black}{accounts for the 95$\%$ transmission of the beam splitter (BS)}, while all remaining simulation parameters are those listed in Table~\ref{tab:Assumptions}.

\justify
As shown in Figure \ref{fig:Trend}a, increasing the GS altitude ($h_{GS}$) significantly improves the BER, reaching values close to $10^{-15}$ at the highest altitude considered. This improvement is mainly due to the reduction of near-ground turbulence effects. As $h_{GS}$ increases, the Fried parameter in Equation \ref{eq:Fried} increases, thereby reducing beam-spreading losses and allowing the optimization algorithm to select larger values of $W_{T0}$, as shown in Figure \ref{fig:Trend}b. 
\textcolor{black}{Nevertheless, Figure \ref{fig:Trend}a also reveals an interesting feature of the system: the BER does not necessarily exhibit a monotonically decreasing trend as the boresight error increases. Under certain operating conditions, the BER initially improves, reaches a local minimum and subsequently increases. This apparent discrepancy highlights the fact that the received power alone is not sufficient to characterize the system performance, since the BER is strongly affected by pointing-induced fading.
A closer inspection of Figure \ref{fig:Trend}b helps explain this behavior. For a given boresight error, the optimized transmitter diameter increases with GS altitude, as the reduced turbulence penalty allows the system to exploit a larger transmitting aperture. However, this increase gradually saturates for boresight errors exceeding approximately $2.33~\mu$rad, as the beam diameter approaches its limiting value and, consequently, the transmitter gain tends towards saturation. As a result, no further improvement in $\mathrm{SNR}_0$ is observed, while the pointing-error penalty remains significant. In this regime, the system becomes more sensitive to pointing-induced losses, which can ultimately lead to BER degradation. 
This behavior is related to the adopted optimization strategy. Unlike approaches in which the transmitter aperture is kept fixed and the transmitted optical power is varied \cite{sanchez2025irs, yang2014free, zhu2024average, xu2025satellite},
the present design assumes a constant transmitter input power and optimizes the beam divergence angle, and consequently the equivalent transmitter diameter $W_{T0}$, to maximize the received optical power. Therefore, the power-optimal configuration does not necessarily correspond to the BER-optimal configuration, particularly when pointing-induced fading becomes the dominant impairment.}

\justify
Figure \ref{fig:Elevation_1} shows the effect of the satellite elevation angle $\psi$. Higher elevation angles reduce the atmospheric path length and therefore mitigate scintillation and turbulence-induced losses. At near-zenith conditions, the BER reaches values in the range of $10^{-9}$--$10^{-10}$. Unlike the altitude sweep, the optimized transmitter diameter decreases as the elevation angle increases, because the reduced turbulence penalty allows the optimum to shift toward smaller apertures, which are less sensitive to pointing errors.\\
These results confirm that GS siting is a key design driver for optical feeder links. Low-latitude, high-altitude sites provide the best optical performance; however, practical constraints such as access to high-capacity fiber infrastructure, site availability, and operational logistics must also be considered. 
\\
\textcolor{black}{Compared with the altitude sweep, the BER curves in Figure \ref{fig:Elevation_1} exhibit a monotonically decreasing behaviour as the elevation angle increases. This indicates that the improvement associated with the reduced atmospheric path length dominates the pointing-error penalty, without exhibiting the same sensitivity to pointing errors observed in the altitude-dependent analysis. Furthermore, the results indicate that increasing the GS altitude can provide a particularly significant BER improvement, confirming that the system performance is strongly influenced by turbulence-induced losses. In the considered configuration, reducing the atmospheric turbulence contribution through an increase in GS altitude therefore represents a particularly effective means of improving link reliability.}

\subsection{Inter-satellite and GEO--Moon segments}
\begin{figure}[H] 
    \centering
    \includegraphics[width = 1\textwidth]{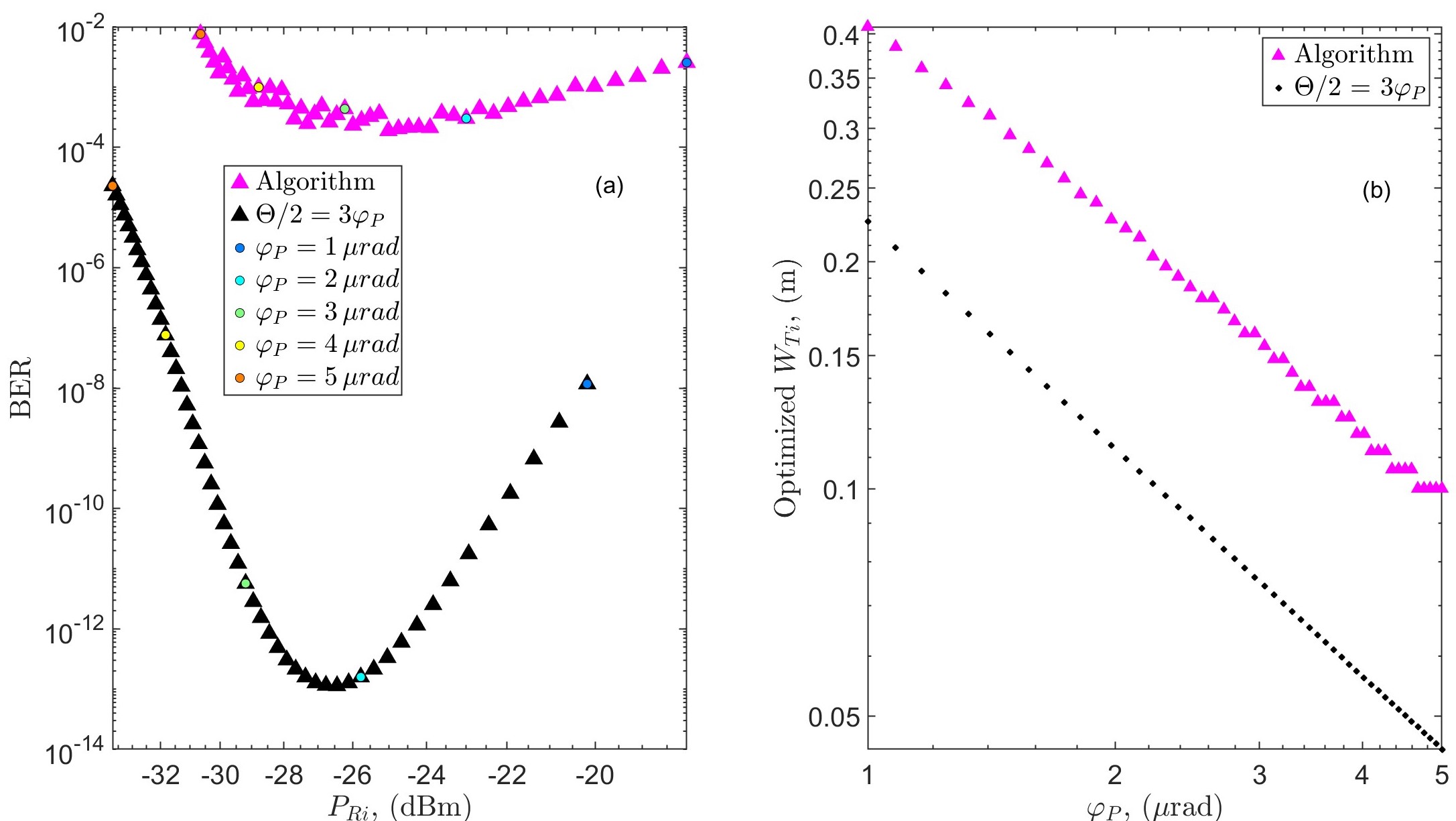}
    \caption{Conf A. Comparison between upstream algorithm and design constrain. Case $\lambda$ = 1064 nm. (a) $P_{R1}$, BER vs boresight angle ($\varphi_P$). (b) Emitter diameter ($W_{Ti}$) vs boresight angle.}
    \label{fig:InterCheck}
\end{figure}

\justify
In the inter-satellite and GEO--Moon segments, atmospheric losses are absent and performance is mainly limited by diffraction and residual pointing errors. \\
Under these conditions, the transmitter diameter plays a different role than in the atmospheric feeder link. Increasing the equivalent transmitter diameter reduces beam divergence and improves the received optical power; however, it also increases the sensitivity of the link to boresight and jitter errors. Consequently, an optimal transmitter diameter must again be identified by balancing optical gain and pointing robustness \cite{mohan2014pointing}.
Nevertheless, the application of the previous optimisation process proves to be inefficient. The reason lies in the absence of additional spreading losses, which were involved in the first upstream segment. In that scenario, the emitter was optimised by considering these additional losses, which help to reduce sensitivity to pointing misalignment. Instead, in these segments the beam will be extremely collimated and therefore higher sensitive to pointing errors \cite{mohan2014pointing}. As example, the use of the previous algorithm while still assuming a pointing accuracy of 1 $\mu$rad and a residual jitter of 0.5 $\mu$rad, returns an emitter diameter of 0.41 m for 1064 nm and 0.6 m for 1550 nm. Considering the receiver at $S_{2,3}$ in Conf A, situated at an average distance of 57,000 km, the radius of the propagated beam is 94.2 m for 1064 nm and 137.2 m for 1550 nm. The spatial deviation due to both boresight and jitter is approximately 85.5 m, which leads to an increase in channel fading. 
A possible solution is to dimension the emitter according to pointing accuracy, assuming the latter to be a fraction of the transmitter’s divergence angle 
By imposing $\Theta_T/2 = 3\varphi_{P}$, with $\varphi_{P}$ = 1 $\mu$rad , emitter diameters of 0.23 m for 1064 nm and 0.33 m for 1550 nm are obtained. In this way, increasing the divergence angle allows for the attenuation of pointing losses, at the expense of a reduction in power at the receiver due both to the lower transmission gain, and to the smaller ratio between the receiver diameter and the beam diameter \cite{carrillo2023effects}. This trade-off highlights the coupling between pointing robustness and link efficiency, requiring a careful design of the transmitter and pointing subsystem in order to achieve an optimal balance between tolerance to misalignment and link performances. \\
To better illustrate this trade-off, Figure \ref{fig:InterCheck} presents the variation of the received optical power $P_{R_i}$ and BER for Configuration~A, as a function of boresight pointing error, assuming a fixed pointing jitter of $\sigma_{\mathrm{jitter}}=0.5~\mu$rad and a receiver aperture of $D_{R_i}=0.6$~m. Two transmitter-aperture design strategies are compared: the optimization approach used for the atmospheric feeder link and the divergence-based design constraint $\Theta_T/2=3\phi_P$.
The feeder-link optimization yields higher received optical power because it selects larger transmitter apertures and therefore narrower beams. However, in vacuum relay links this also increases sensitivity to residual boresight and jitter errors, producing a significant BER penalty. Conversely, the divergence-based design reduces the transmitter aperture, increasing the beam divergence and improving robustness against pointing fluctuations, at the expense of lower received optical power.
The results in Figure \ref{fig:InterCheck}a show that the minimum BER is not necessarily achieved at the maximum received power. Instead, the optimum results from a trade-off between optical gain and pointing robustness. As the boresight error increases, the transmitter aperture must be reduced to preserve sufficient pointing tolerance, as shown in Figure \ref{fig:InterCheck}b. Therefore, for the vacuum relay segments, a slightly wider beam can provide better BER performance than a highly collimated beam with higher received power.

\begin{figure}[H] 
    \centering
    \includegraphics[width = 1\textwidth]{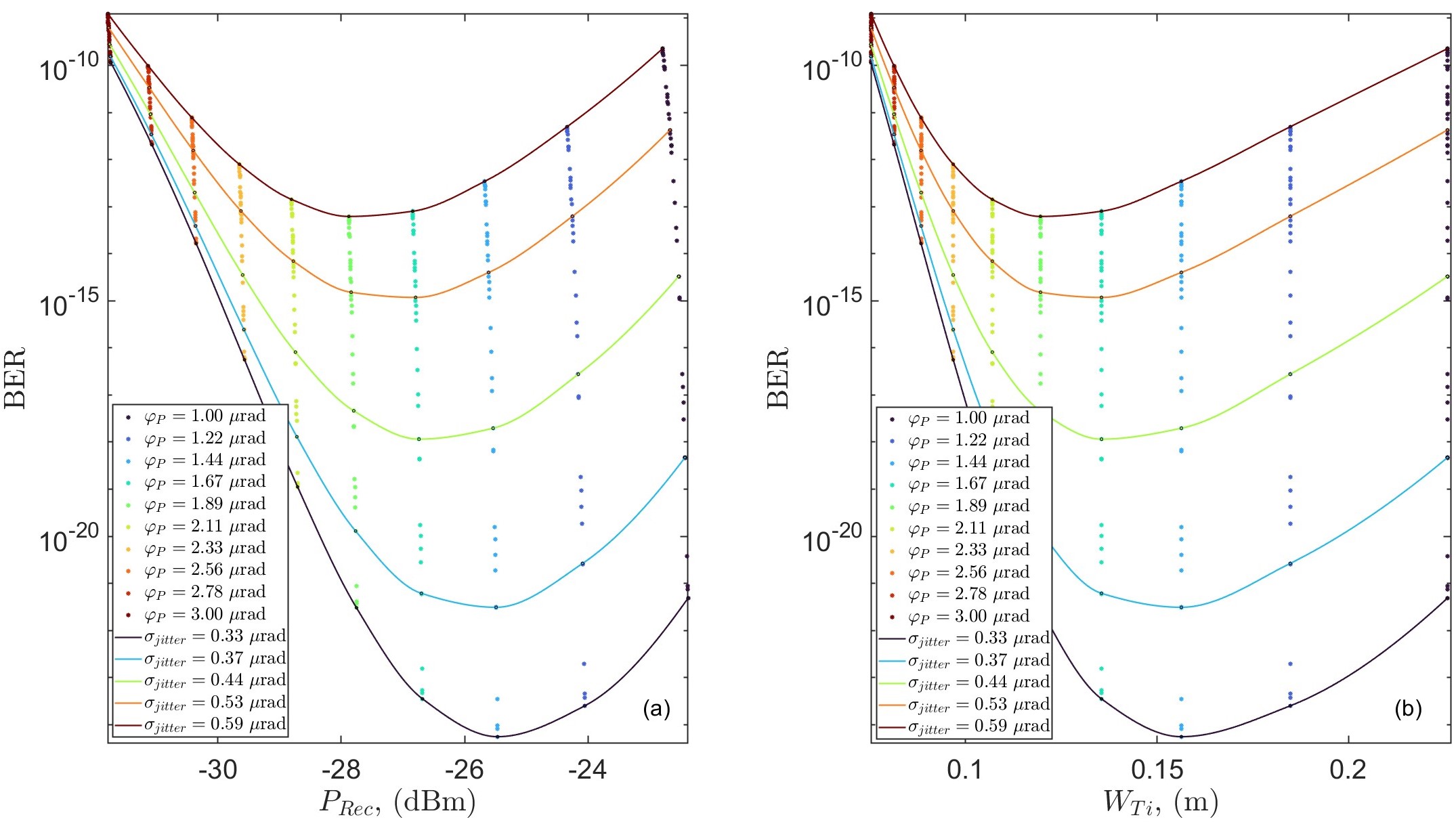}
    \caption{Conf A, case $\lambda$ = 1064 nm. (a) $P_{R1}$, BER vs boresight and jitter angle ($\varphi_P, \sigma_{jitter}$). (b) Emitter diameter ($W_{Ti}$) vs BER as function of boresight and jitter angle.}
    \label{fig:Inter}
\end{figure}

\justify
Figure \ref{fig:Inter} extends the previous analysis by jointly considering boresight error and pointing jitter. The boresight error is varied between 1 and 3~$\mu$rad, while the jitter standard deviation is swept around the nominal value of $\sigma_{\mathrm{jitter}}=0.5~\mu$rad. The solid contour lines indicate constant jitter levels, and the received power is again reported before APD multiplication.
The results show that jitter shifts the operating point towards either improved or degraded performance depending on whether the instantaneous jitter level is lower or higher than its nominal value. Even under the most demanding pointing conditions considered, the minimum uncoded BER remains on the order of $10^{-6}$, confirming that the divergence-based transmitter design provides significant robustness against combined boresight and jitter errors.

\begin{figure}[H] 
    \centering
    \includegraphics[width = 0.6\textwidth]{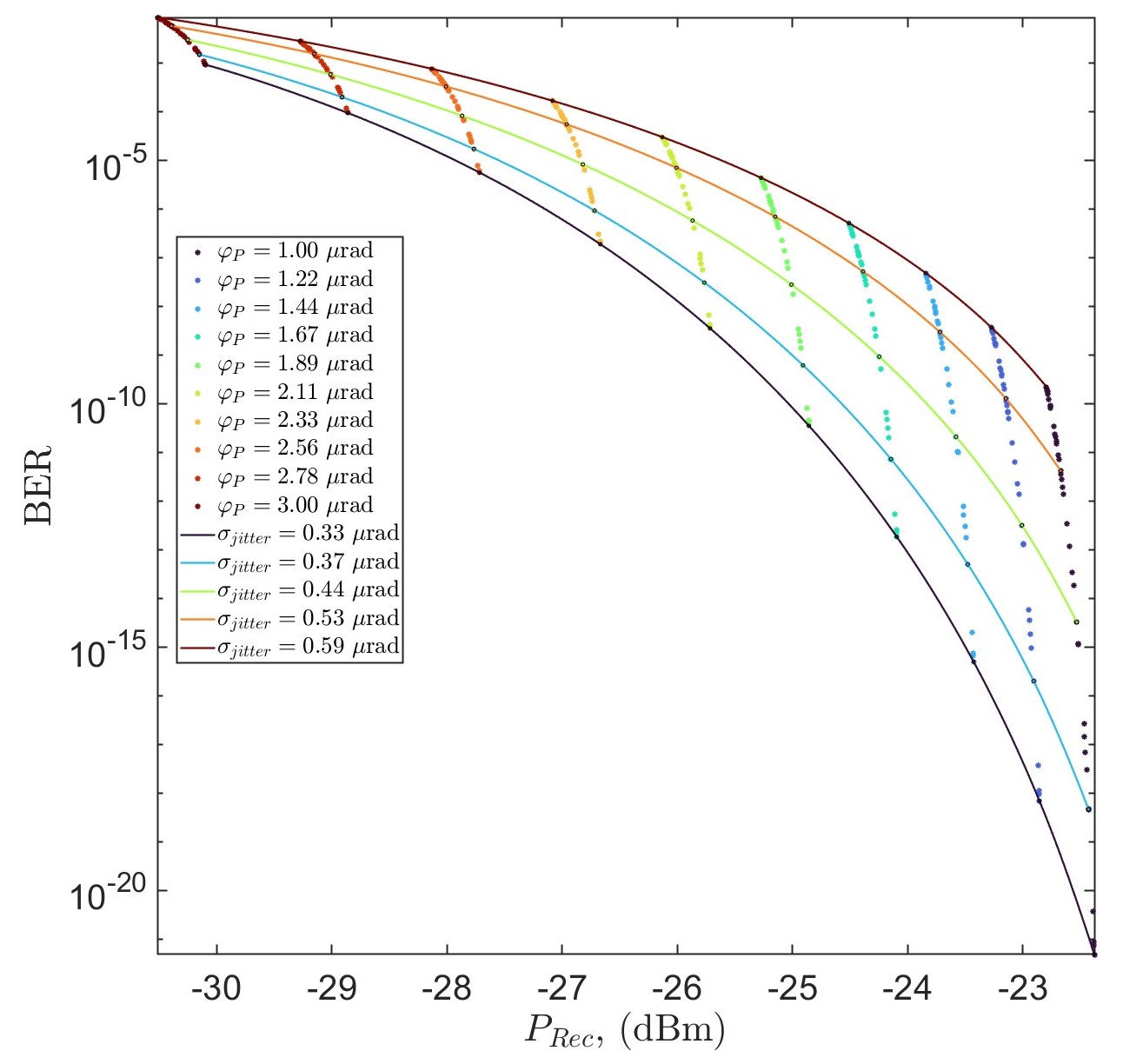}
    \caption{Conf A, case $\lambda$ = 1064 nm. (a) $P_{R1}$, BER vs boresight, with $W_{Ti}$ = 0.23 m and $\sigma_{jitter}$ = 0.5 $\mu$rad.}
    \label{fig:IntDfix}
\end{figure}

\justify
In practical implementations, however, the transmitter diameter is fixed once the optical terminal has been designed. Therefore, the system must tolerate non-nominal pointing conditions without modifying the optical aperture. This behaviour is illustrated in Figure \ref{fig:IntDfix}, by assuming a fixed transmitter diameter of $W_{T_i}=0.23$~m.

\justify
The best performance is obtained when the selected beam divergence is consistent with the nominal pointing requirement used in the design rule, namely $\Theta/2=3\phi_P$, for $\phi_P=1~\mu$rad. For boresight errors larger than approximately $2.6~\mu$rad, the BER cannot be kept below $10^{-3}$ under the assumed 3~W transmitted power. This threshold identifies a practical ATP requirement for the vacuum relay segments. Beyond this limit, either improved pointing accuracy or higher transmitted optical power would be required. Since the present analysis assumes a conservative onboard optical power of 3~W, increasing the amplifier output power remains a possible margin-recovery strategy; indeed, previous GEO--Moon optical link studies have considered transmitted powers as high as 15~W~\cite{ciaramella2023designing}.
\\
The same design considerations apply to the vacuum portions of the return link, where atmospheric turbulence-induced spreading and beam wandering are absent and the dominant design trade-off remains the balance between received power and pointing robustness. 
\\
\textcolor{black}{Finally, the same design criterion is applied to the GEO--Ground downlink. Although atmospheric turbulence is present along this propagation path, the scintillation contribution is evaluated under a plane-wave assumption. Consequently, unlike in the GS--GEO uplink, the transmitted beam radius does not explicitly enter in the scintillation term, which therefore remains independent from the transmitter aperture. The optimization is thus governed by the trade-off between received optical power and pointing-error losses, with scintillation contributing as an independent impairment.}

\section{Representative System-Level Case Study}
\label{sec5}
\justify
{\color{black}The representative system-level case study brings together the orbital configurations and the optical link models to compare the performance of the complete GEO-relayed Earth--Moon route. The Ground--GEO atmospheric feeder, inter-satellite connections, and GEO--Moon segment are evaluated using the transmitter-aperture criteria established for their respective propagation regimes.}
\\
Both operating wavelengths, \mbox{$\lambda=1064$~nm} and \mbox{$\lambda=1550$~nm} are evaluated for both configurations. Unless otherwise stated, the boresight pointing error is set to $1~\mu$rad and the residual pointing jitter to $\sigma_{\mathrm{jitter}}=0.5~\mu$rad. \textcolor{black}{The optimized equivalent ground-transmitter diameters are $W_{T0}=0.21$~m at 1064~nm and $W_{T0}=0.27$~m at 1550~nm}, whereas the satellite transmitter diameters are $W_{T_i}=0.23$~m and $W_{T_i}=0.33$~m, respectively. The remaining simulation parameters are listed in Table~\ref{tab:Assumptions}. The onboard GEO transmitter power is set to 3~W, while the lunar transmitter power is set to 10~W. \\
In the atmospheric feeder segment, both uplink and downlink -Table \ref{tab:LinkTerms_GS_GEO}-, $\lambda = $1550~nm provides the highest received power because of lower free-space attenuation and weaker turbulence-related losses, about 4 and 2 dBm, respectively. \textcolor{black}{Furthermore, the high received optical power in the downlink segment indicates that the onboard laser transmitter power could be reduced while still ensuring the required link performance.}

\begin{table}[H]
\centering
\scriptsize
\begin{tabular}{|>{\centering\arraybackslash}m{4.2cm}|c|c|}
\hline
\multirow{2}{*}{\bfseries Link terms} &
\bfseries Uplink &
\bfseries Downlink \\
\cline{2-3}
&
\bfseries $\lambda=1064 / 1550$ nm &
\bfseries $\lambda=1064 / 1550$ nm \\
\hline
Transmitted Power, $P_{T_i}$ (dBm) & 47.78 & 35 \\
Transmitter Gain, $G_{T_i}$ (dB) & 118.31 / 117.16 & 118.91  \\
Receiver Gain, $G_{R_i}$ (dB) & 122.29 / 120.21 & 130.25 / 128.17 \\
Mechanical Pointing Loss, $L_{PE_{0}}$ (dB) & -1.24 / -0.96 & -1.42 \\
Atmospheric Loss, $\tau_{Atm}$ (dB) & -1.20 / -0.66 & -1.20 / -0.66 \\
Spreading Loss, $L_{Bs}$ (dB) & -7.27 / -5.98 & / \\
Scintillation Loss, $L_{Sci}$ (dB) & -10.76 / -8.83 & -4.02 / -3.13 \\
Beam Wander Pointing Loss, $L_{Bw}$ (dB) & -1.27 / -1.35 & / \\
Average Free Space Loss, $L_{FS_{0-1}}$ (dB) & -293.03 / -289.76 & -293.03 / -289.76 \\
\hline
Received Power, $P_{R_1} (95\%)$ (dBm) & -26.61 / -22.60 & -15.51 / -13.34 \\
\hline
\end{tabular}
\caption{Link budget estimation for the GS--GEO and GEO--GS segments after transmitter optimization.}
\label{tab:LinkTerms_GS_GEO}
\end{table}

\justify
In the vacuum relay segments -Table \ref{tab:LinkTerms_Vacuum}-, the wavelength dependence is weaker and performance is mainly governed by diffraction, telescope gains and pointing losses. Configuration~B gives a small Moon--GEO improvement -0.2 dB- because of its shorter average distance, whereas the inter-satellite return budget is unchanged by propagation direction.
However, the results again show a moderate advantage for $\lambda=1550$~nm, with received optical power values approximately 1.2~dB higher than those obtained at 1064~nm. 
\begin{table}[H]
\centering
\footnotesize
\begin{tabular}{|l|c|c|c|}
\hline
\bfseries Parameter & \bfseries Sat$_1$--Sat$_{2,3}$ & \bfseries Sat$_i$--Moon & \bfseries Moon--Sat$_i$ \\
\hline

Wavelength (nm) & 1064 / 1550 & 1064 / 1550 & 1064 / 1550 \\
Transmitted Power, $P_{T_i}$ (dBm) & 35.0 / 35.0 & 35.0 / 35.0 & 40.0 / 40.0 \\
Transmitter Gain, $G_{T_i}$ (dB) & 118.91 / 118.91 & 118.91 / 118.91 & 118.91 / 118.91 \\
Receiver Gain, $G_{R_j}$ (dB) & 122.29 / 120.21 & 130.25 / 128.17 & 122.29 / 120.21 \\
Pointing Loss, $L_{PE_i}$ (dB) & -1.42 / -1.42 & -1.42 / -1.42 & -1.42 / -1.42 \\
\hline

Free Space Loss, $L_{FS}$ Conf A (dB) & 
-296.95 / -293.69 & -312.58 / -309.32 & -312.58 / -309.32 \\
Free Space Loss, $L_{FS}$ Conf B (dB) & 
-298.72 / -295.45 & -312.41 / -309.14 & -312.41 / -309.14 \\
\hline

Received Power, $P_{Ri} (95\%)$ Conf A (dBm) & 
-22.39 / -21.20 & -30.29 / -29.11 & -33.02 / -31.84 \\
Received Power, $P_{Ri} (95\%)$ Conf B (dBm) & 
-24.15 / -22.97 & -30.12 / -28.93 & -32.85 / -31.66 \\
\hline

\end{tabular}
\caption{Link budget estimation for vacuum relay segments.}
\label{tab:LinkTerms_Vacuum}
\end{table}

\justify
The performance of the system is evaluated through the estimation of the link margin (LM), defined as the ratio between the received power and the minimum required power ($P_{req}$) needed to achieve a specific BER with a given data rate. 
As a rule of thumb, a link margin of at least 2 dB must be achieved and it is expressed through Equation \ref{eq:LM} \cite{lim2020performance}
\begin{equation}
 \operatorname{LM} = \frac{P_R}{P_{req}} = \frac{P_R \, \lambda}{N_b \, R \, h \, c}
 \label{eq:LM}
\end{equation}
\justify
where \(N_{b}\) is the receiver sensitivity [photons/bit], \emph{R} is the data rate, \emph{h} is the Planck's constant and \emph{c} the speed of light.
Assuming $N_b=255$ photons/bit~\cite{giggenbach2023link} and a data rate of $R=1$~Gbps for both uplink and downlink transmission, the photon-count sensitivity relation gives required received powers of $-43.22$~dBm at 1064~nm and $-44.85$~dBm at 1550~nm. 
Table~\ref{tab:BER_LM} summarizes the link margins for all segments, wavelengths, directions and configurations. All exceed the 2~dB requirement, confirming the feasibility of the proposed architecture. The highest margins are achieved in the Ground--GEO feeder links, while the Moon--GEO segment yields the lowest due to the lower lunar transmit power assumed in the study.
These margins also indicate potential design flexibility, either to increase the data rate beyond 1~Gbps or to reduce the transmitted optical power or receiver aperture in future optimized implementations. In particular, the large margins of the Ground--GEO and GEO--Ground feeder segments provide additional tolerance against non-ideal atmospheric conditions, including moderate meteorological attenuation in the range of 5--10~dB as estimated from Equation \ref{eq:BeerLaw}.
Finally, Table~\ref{tab:BER_LM} reports the estimated uncoded BER values after optimizing the APD multiplication factor for each segment. The multiplication factor is independently optimized for each link segment to maximize the electrical SNR at the APD/TIA output.
The results confirm that all segments achieve BER values below $10^{-4}$. For the Ground-GEO and GEO-Ground feeder link, $\lambda$ = 1550 nm offers superior performance over 1064~nm, where the stronger atmospheric-turbulence penalty leads to a higher BER. This confirms the advantage of 1550~nm for the atmospheric feeder. For the vacuum relay segments, both configurations provide BER values well below $10^{-4}$, with several cases below $10^{-6}$.
{\color{black}Overall, the analytically averaged BER results complement the link-margin analysis and support the feasibility of the proposed GEO-relay architecture under the adopted clear-sky, pointing, and receiver assumptions.}

\begin{table}[ht]
\centering
\scriptsize
\begin{tabular}{|l|l|l|c|c|}
\hline
\textbf{Conf} & \textbf{Case} & \textbf{Segment} &
\textbf{LM (dB), $\lambda=1064/1550$ nm} &
\textbf{BER, $\lambda=1064/1550$ nm} \\
\hline

\multirow{6}{*}{A}
& \multirow{3}{*}{U}
    & GS--Sat$_1$ & 16.61 / 22.25 & $1.9\times10^{-6}$ / $<10^{-6}$ \\
&   & Sat$_1$--Sat$_{2,3}$ & 20.83 / 23.65 & $<10^{-6}$ / $<10^{-6}$ \\
&   & Sat$_{2,3}$--Moon & 12.92 / 15.74 & $<10^{-6}$ / $<10^{-6}$ \\
\cline{2-5}

& \multirow{3}{*}{D}
    & Moon--Sat$_{2,3}$ & 10.20 / 13.01 & $2.9\times10^{-5}$ / $<10^{-6}$ \\
&   & Sat$_{2,3}$--Sat$_1$ & 20.83 / 23.65 & $<10^{-6}$ / $<10^{-6}$ \\
&   & Sat$_1$--GS & 27.26 / 31.51 & $<10^{-6}$ / $<10^{-6}$ \\
\hline

\multirow{6}{*}{B}
& \multirow{3}{*}{U}
    & GS--Sat$_i$ & 16.61 / 22.25 & $1.9\times10^{-6}$ / $<10^{-6}$ \\
&   & Sat$_1$--Sat$_2$ & 19.07 / 21.88 & $<10^{-6}$ / $<10^{-6}$ \\
&   & Sat$_i$--Moon & 13.09 / 15.92 & $<10^{-6}$ / $<10^{-6}$ \\
\cline{2-5}

& \multirow{3}{*}{D}
    & Moon--Sat$_i$ & 10.37 / 13.19 & $2.3\times10^{-5}$ / $<10^{-6}$ \\
&   & Sat$_{2,3}$--Sat$_1$ & 19.07 / 21.88 & $<10^{-6}$ / $<10^{-6}$ \\
&   & Sat$_1$--GS & 27.26 / 31.51 & $<10^{-6}$ / $<10^{-6}$ \\
\hline

\end{tabular}
\caption{Estimated link margin (LM) and bit error rate (BER) for uplink (U) and downlink (D) scenarios at both wavelengths.}
\label{tab:BER_LM}
\end{table}

\begin{figure}[H] 
    \centering
    \includegraphics[width = 0.6\textwidth]{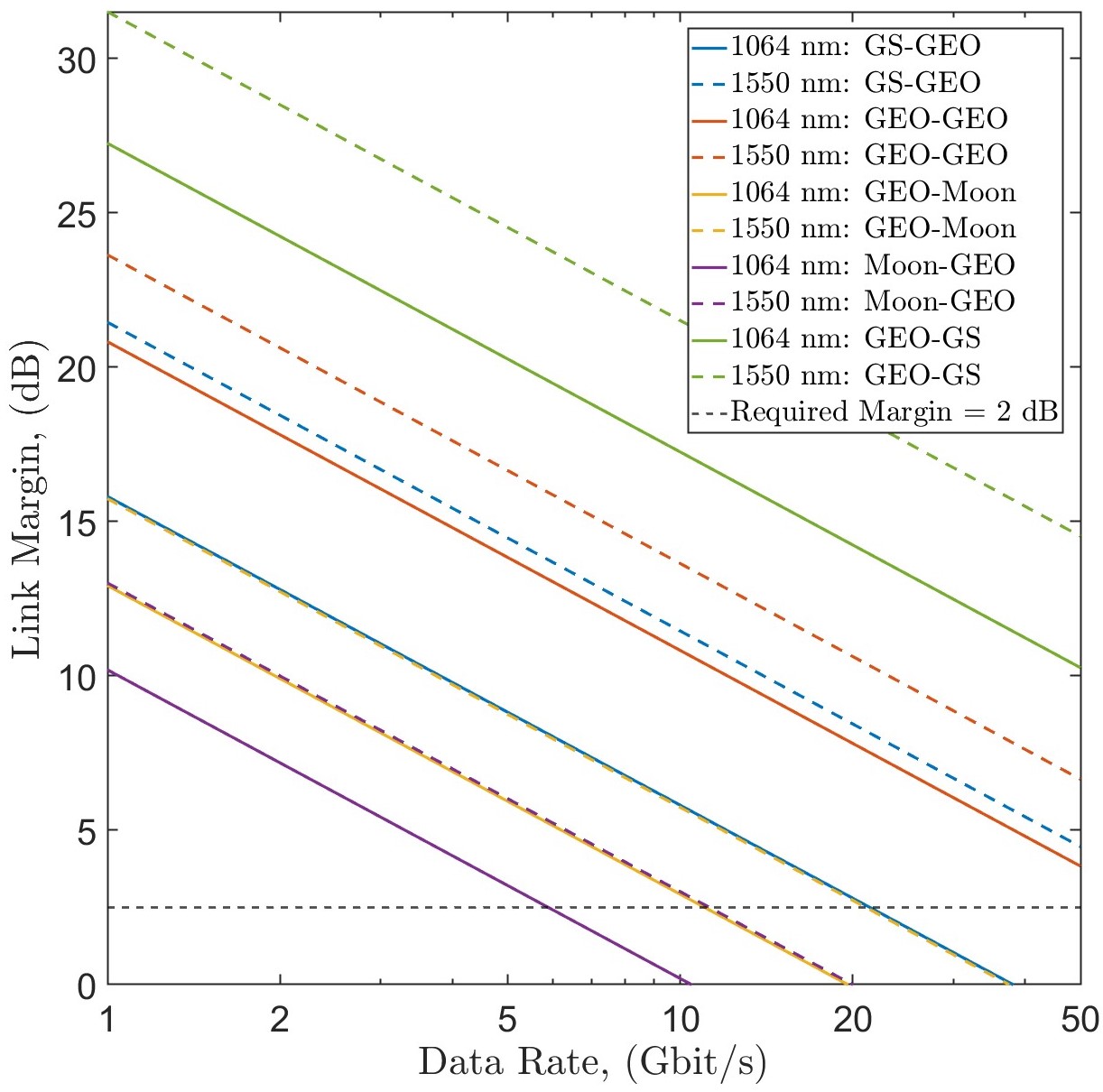}
    \caption{Link margin versus data rate for Configuration A across all the propagation segments. Solid and dashed lines represent 1064 nm and 1550 nm, respectively. The horizontal dotted line indicates the required link margin of 2 dB.}
    \label{fig:DataRate_LM}
\end{figure}

\justify
\textcolor{black}{
Finally, in view of the increasing demand for high-capacity data systems, the potential for increasing the Data Rate beyond 1 Gbit/s is investigated. Figure \ref{fig:DataRate_LM} shows the link margin as a function of the Data Rate for all propagation segments and for both optical bands.  
The minimum link margin is still 2 dB, and the intersection of each curve with this threshold identifies the maximum Data Rate supportable by the corresponding segment under the considered scenario. The results show that several segments can sustain Data Rates well above 1 Gbit/s, with some maintaining the required margin even beyond 50 Gbit/s. The overall end-to-end Data Rate is ultimately constrained by the propagation segment, which identifies the main bottleneck and the available capacity of the proposed architecture.
}

\section{Conclusions}
\label{sec6}
\justify

{\color{black}
This study assessed a three-satellite GEO relay architecture for bidirectional Earth--Moon optical communications by combining orbital coverage analysis with a segment-wise evaluation of optical link performance. Two orbital configurations were considered, differing in their achievable lunar coverage and terminal requirements. Configuration A reduces the number of GEO terminals required for direct lunar tracking but retains an average geometrical blackout of approximately 110 minutes per day. Configuration B removes this geometrical blackout by allowing all three satellites to establish a lunar link, at the cost of greater terminal complexity. 
\\
From a telecommunications perspective, the analysis addressed the Ground--GEO, GEO--GEO, and GEO--Moon links, considering the propagation impairments specific to each segment. The Ground--GEO feeder is particularly sensitive to atmospheric attenuation, scintillation, beam spreading, beam wander, and pointing errors, whereas the vacuum relay segments are predominantly constrained by diffraction and pointing accuracy. The transmitter-aperture optimization, performed at fixed transmitted optical power, further highlights the role of aperture size in determining beam divergence and the associated segment-dependent losses. 
Under the clear-sky propagation conditions and reference terminal assumptions adopted here, all evaluated segments exhibit link margins exceeding 2 dB.
Overall, the results support the feasibility of the proposed GEO architecture for bidirectional lunar optical communications, with a reference data rate of 1 Gbit/s providing a baseline for high-volume scientific data return and future lunar communication services. The extended data-rate analysis further provides insight into the potential for higher-capacity operation.
Future work will address adaptive optics, geographically distributed ground stations, and hybrid RF/FSO operation to improve availability under variable atmospheric conditions.
}


\section*{Acknowledgements}
\justify
This work was carried out within the Space It Up! project, funded by the Italian Space Agency (ASI) under Contract No. 2024-5-E.0, in the framework of the call “Attività spaziali” (Prot. CI-2022-DSR-042) of the Italian Ministry of University and Research (MUR), issued under Notice No. 341 of 15/03/2022 for Extended Partnerships for basic research projects

\section*{Declaration of competing interest}
\justify
The authors declare that they have no known competing financial interests or personal relationships that could have appeared to influence the work reported in this paper.

\bibliographystyle{unsrt}
\bibliography{reffull}
\end{document}